\documentclass[11pt]{article}

\usepackage[T1]{fontenc}
\usepackage{lmodern}
\usepackage{microtype}
\usepackage{amsmath}
\usepackage{amssymb}
\usepackage{amsthm}
\usepackage{mathtools}
\usepackage{booktabs}
\usepackage{array}
\usepackage{authblk}
\usepackage{geometry}
\usepackage{xcolor}
\usepackage{tikz}
\usetikzlibrary{shapes.geometric}
\usepackage{placeins}
\usepackage{hyperref}

\hypersetup{
  colorlinks=true,
  linkcolor=blue!55!black,
  citecolor=blue!55!black,
  urlcolor=blue!55!black
}

\theoremstyle{plain}
\newtheorem{theorem}{Theorem}[section]
\newtheorem{proposition}[theorem]{Proposition}
\newtheorem{lemma}[theorem]{Lemma}
\newtheorem{corollary}[theorem]{Corollary}
\newtheorem{conjecture}[theorem]{Conjecture}

\theoremstyle{definition}

\newtheorem{example}[theorem]{Example}

\theoremstyle{remark}
\newtheorem{remark}[theorem]{Remark}

\newcommand{\C}{\mathbb C}
\newcommand{\F}{\mathbb F}
\newcommand{\CP}{\mathbb{CP}}
\newcommand{\M}{\mathcal M}
\newcommand{\Hilb}{\mathcal H}
\newcommand{\ket}[1]{\lvert #1\rangle}
\newcommand{\bra}[1]{\langle #1\rvert}
\newcommand{\braket}[2]{\langle #1\mid #2\rangle}
\newcommand{\proj}[1]{\lvert #1\rangle\!\langle #1\rvert}
\DeclareMathOperator{\Tr}{Tr}
\DeclareMathOperator{\PSU}{PSU}
\DeclareMathOperator{\PU}{PU}
\DeclareMathOperator{\SU}{SU}

\title{Maximally entangled states are non-displaceable\\ in prime-power local dimensions}

\author[1,2]{Adam Sawicki\thanks{Email: \texttt{a.sawicki@cft.edu.pl}}}
\author[3]{Aleksandra Bor\'owka}
\author[1,4]{Karol {\.Z}yczkowski}

\affil[1]{Center for Theoretical Physics, Polish Academy of Sciences,
Aleja Lotnik\'ow 32/46, 02-668 Warszawa, Poland}
\affil[2]{Guangdong Technion--Israel Institute of Technology,
241 Daxue Road, Jinping District, Shantou, Guangdong, China}
\affil[3]{Faculty of Mathematics, Jagiellonian University,
30-348 Krak\'ow, Poland}
\affil[4]{Faculty of Physics, Astronomy and Applied Computer Science,
Jagiellonian University, 30-348 Krak\'ow, Poland}

\date{October 13, 2026}

\begin{document}

\maketitle

\begin{abstract}
Let $\M_d\subset\CP^{d^2-1}$ denote the manifold of maximally entangled
pure states of a bipartite $d\times d$ system.  If $d$ is a prime
power, we prove that $\M_d\cap U\M_d\neq\varnothing$ for every
$U\in U(d^2)$.  This settles, in every prime-power local dimension,
the mutually-entangled-state conjecture of \cite{PuchalaEtAl} and its
equivalent unitary-times-Bell-is-Bell formulation in
\cite{BrahmachariEtAl}. 
In fact, we prove the stronger symplectic statement 
that $\M_d$ meets its image under every Hamiltonian
diffeomorphism of $\CP^{d^2-1}$; since
$H^1(\CP^{d^2-1};\mathbb R)=0$, this includes every symplectomorphism
in the identity component.  The proof identifies $\M_d$ with the monotone
Lagrangian manifold $\PSU(d)$ and uses non-vanishing self-Floer cohomology in
the corresponding prime characteristic.  We also provide a direct
$KAK$ proof for $d=2$ and describe Bell-diagonal examples in arbitrary dimension.
\end{abstract}

\section{Introduction}

Entanglement is not a property of a quantum state 
in isolation: it is defined
relative to a choice of subsystems.  This dependence can be formulated
without assuming a tensor factorization in advance.  Let $\Hilb_N$ be a
Hilbert space of dimension $N=d^2$ and let
$\mathcal A=\operatorname{End}(\Hilb_N)$ be its full observable algebra.
A bipartite tensor-product structure is specified by two commuting
matrix subalgebras $\mathcal A_A,\mathcal A_B\subset\mathcal A$, each
isomorphic to $\operatorname{End}(\C^d)$, which together generate
$\mathcal A$.  After choosing coordinates adapted to these algebras,
one obtains
\begin{equation}
  \Hilb_N\cong\C^d\otimes\C^d,
  \qquad
  \mathcal A_A=\operatorname{End}(\C^d)\otimes I_d,
  \qquad
  \mathcal A_B=I_d\otimes\operatorname{End}(\C^d).
  \label{eq:standard-tps}
\end{equation}
Thus the observable algebras determine which degrees of freedom are
called local, and entanglement is relative to this algebraic choice
\cite{ZanardiVirtual}.

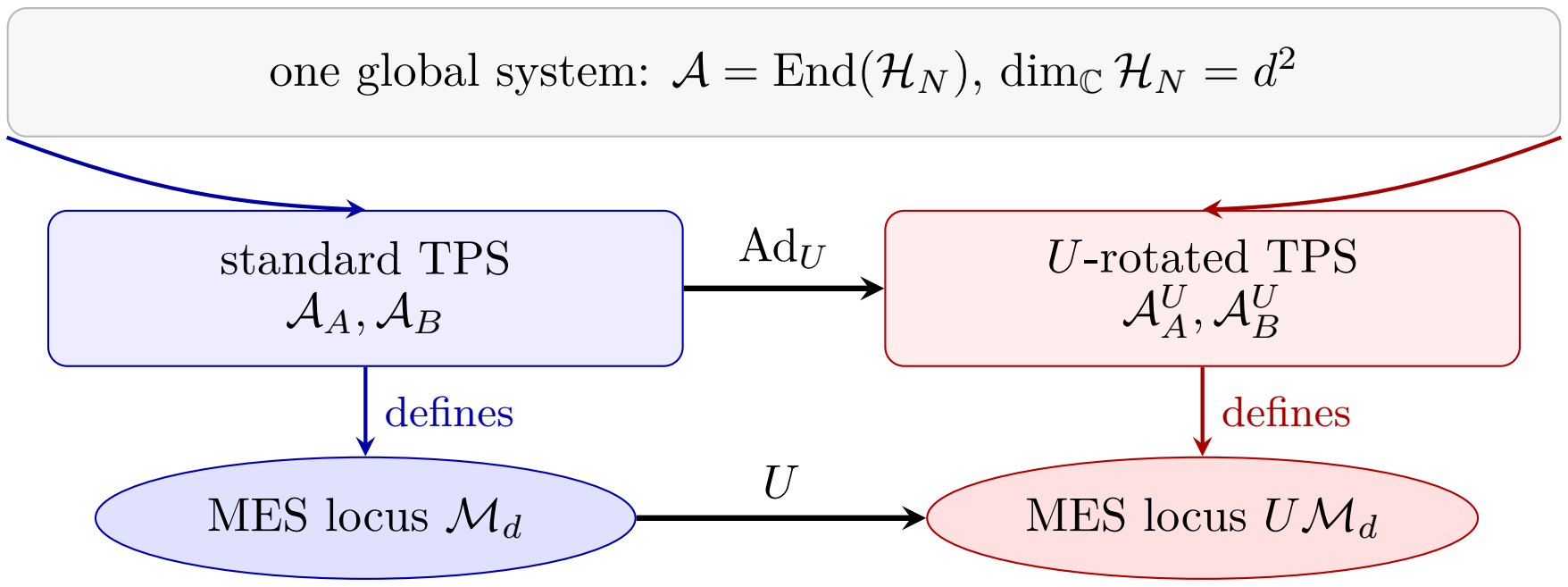
\begin{figure}[htbp]
  \centering
  \begin{tikzpicture}[font=\small,>=stealth]
    \node[
      draw=gray!55, rounded corners=4pt, fill=gray!6,
      minimum width=11.5cm, minimum height=0.95cm, align=center
    ] (global) at (0,2.05)
      {one global system:
       $\mathcal A=\operatorname{End}(\Hilb_N)$,
       $\dim_{\C}\Hilb_N=d^2$};

    \node[
      draw=blue!70!black, rounded corners=4pt, fill=blue!7,
      minimum width=4.7cm, minimum height=1.15cm, align=center
    ] (standard) at (-3.1,0.45)
      {standard TPS\\[-1pt]
       $\mathcal A_A,\mathcal A_B$};
    \node[
      draw=red!70!black, rounded corners=4pt, fill=red!7,
      minimum width=4.7cm, minimum height=1.15cm, align=center
    ] (rotated) at (3.1,0.45)
      {$U$-rotated TPS\\[-1pt]
       $\mathcal A_A^U,\mathcal A_B^U$};

    \draw[->,thick,blue!65!black]
      (global.south west) to[bend right=9] (standard.north);
    \draw[->,thick,red!65!black]
      (global.south east) to[bend left=9] (rotated.north);
    \draw[->,very thick]
      (standard.east) -- node[above] {$\operatorname{Ad}_U$}
      (rotated.west);

    \node[
      draw=blue!70!black, ellipse, fill=blue!12,
      minimum width=4.0cm, minimum height=0.9cm, align=center
    ] (mes0) at (-3.1,-1.25)
      {MES locus $\M_d$};
    \node[
      draw=red!70!black, ellipse, fill=red!12,
      minimum width=4.0cm, minimum height=0.9cm, align=center
    ] (mesu) at (3.1,-1.25)
      {MES locus $U\M_d$};
    \draw[->,thick,blue!65!black]
      (standard.south) -- node[right,font=\footnotesize]
      {defines} (mes0.north);
    \draw[->,thick,red!65!black]
      (rotated.south) -- node[right,font=\footnotesize]
      {defines} (mesu.north);
    \draw[->,very thick]
      (mes0.east) -- node[above] {$U$} (mesu.west);
  \end{tikzpicture}
  \caption{A tensor-product structure may be encoded by commuting
  local observable algebras that generate the global algebra.
  Conjugating those algebras by $U$ rotates the tensor-product
  structure and carries its maximally entangled locus from $\M_d$ to
  $U\M_d$.}
  \label{fig:tps-conjugation}
\end{figure}

A global unitary $U\in U(d^2)$ produces another equally valid
tensor-product structure by conjugating the local algebras:
\begin{equation}
  \mathcal A_A^U=U\mathcal A_AU^\dagger,
  \qquad
  \mathcal A_B^U=U\mathcal A_BU^\dagger.
  \label{eq:rotated-tps}
\end{equation}
Commutativity and joint generation are preserved by conjugation.  In
this sense, $U$ may be read either actively, as a gate acting on state
vectors, or passively, as a change of the tensor-product structure used
to interpret a fixed vector.  Figure~\ref{fig:tps-conjugation}
summarizes this correspondence.

Related problem of 
quantifying the distance between a local algebra and its unitary conjugate for spaces with 
a tensor product structure
was recently discussed in \cite{AZ25}.
Fix now the standard identification \eqref{eq:standard-tps}.  For a
normalized vector
$\ket{\psi}\in\Hilb_N$, its reduced state on the first subsystem reads
\[
  \rho_A(\psi)=\Tr_B\proj{\psi}.
\]
The state $|\psi\rangle$  is called  \emph{maximally entangled} if the reduced state is maximally mixed, 
$\rho_A(\psi)=I_d/d$.  Equivalently, all $d$ Schmidt coefficients of
$\ket{\psi}$ are equal to $1/\sqrt d$.  Let
$\M_d\subset\mathbb P(\Hilb_N)$ denote the set of rays of such states.
For the rotated structure \eqref{eq:rotated-tps}, the corresponding
locus is $U\M_d$: indeed,
\begin{equation}
  [\chi]\text{ is maximally entangled for }
  (\mathcal A_A^U,\mathcal A_B^U)
  \quad\Longleftrightarrow\quad
  [U^\dagger\chi]\in\M_d
  \quad\Longleftrightarrow\quad
  [\chi]\in U\M_d.
  \label{eq:tps-mes-locus}
\end{equation}

For a fixed global unitary $U\in U(d^2)$, with the input allowed to
depend on $U$, we ask whether there exist normalized representatives
$\ket{\psi_{\mathrm{in}}}$ and $\ket{\psi_{\mathrm{out}}}$ of rays in
$\M_d$ satisfying
\begin{equation}
  U\ket{\psi_{\mathrm{in}}}
  =e^{i\vartheta}\ket{\psi_{\mathrm{out}}},
  \qquad
  \rho_A(\psi_{\mathrm{in}})
  =\rho_A(\psi_{\mathrm{out}})
  =\frac{I_d}{d},
  \label{eq:ubb}
\end{equation}
This condition is weaker than preservation of the entire maximally
entangled set: only one maximally entangled input-output pair is
required.

In operational terms, failure of this condition would impose a strict
\emph{entanglement ceiling}: even when the input is allowed to range
over all maximally entangled states, the gate $U$ could never produce
a maximally entangled output.  Geometrically, such a ceiling occurs
exactly when $U$ completely separates the maximally entangled locus
from itself.  The result below therefore says that no bipartite
unitary can create an entanglement ceiling in prime-power local
dimension.

\begin{figure}[htbp]
  \centering
  \begin{tikzpicture}[font=\small,>=stealth]
    \begin{scope}[xshift=-3.6cm]
      \draw[rounded corners=9pt,fill=gray!5,draw=gray!45,thick]
        (-3.0,-2.35) rectangle (3.0,2.35);
      \node[text=gray!75,anchor=north west,font=\footnotesize]
        at (-2.9,2.25) {$\CP^{d^2-1}$};
      \draw[thick,fill=blue!15,draw=blue!75!black]
        (-0.75,-0.35) ellipse (1.75cm and 0.78cm);
      \draw[thick,fill=red!15,draw=red!75!black,opacity=0.82,
        rotate around={32:(0.65,0.35)}]
        (0.65,0.35) ellipse (1.75cm and 0.78cm);
      \filldraw[black] (0.02,0.01) circle (2.2pt);
      \node[blue!75!black] at (-1.45,-0.72) {$\M_d$};
      \node[red!75!black] at (1.55,1.03) {$U\M_d$};
      \node[align=center,font=\footnotesize] at (0,-1.72)
        {common maximally entangled ray};
      \draw[->,thin] (0,-1.45) -- (0.02,-0.12);
      \node[font=\bfseries] at (0,-2.78)
        {(a) $d=p^r$: intersection is forced};
    \end{scope}

    \begin{scope}[xshift=3.6cm]
      \draw[rounded corners=9pt,fill=gray!5,draw=gray!45,thick]
        (-3.0,-2.35) rectangle (3.0,2.35);
      \node[text=gray!75,anchor=north west,font=\footnotesize]
        at (-2.9,2.25) {$\CP^{d^2-1}$};
      \draw[thick,fill=blue!15,draw=blue!75!black]
        (-1.25,-0.75) ellipse (1.35cm and 0.68cm);
      \draw[thick,fill=red!15,draw=red!75!black,
        rotate around={-25:(1.25,0.85)}]
        (1.25,0.85) ellipse (1.35cm and 0.68cm);
      \node[blue!75!black] at (-1.35,-0.75) {$\M_d$};
      \node[red!75!black] at (1.25,0.85) {$U\M_d$};
      \draw[->,thick,dashed] (-0.7,-0.05) to[bend left=20]
        node[above] {$U$} (0.7,0.2);
      \node[font=\bfseries] at (0,-2.78)
        {(b) the displacement alternative};
    \end{scope}
  \end{tikzpicture}
  \caption{Maximally entangled input--output pairs as a Lagrangian
  intersection problem.  Panel (a)
  shows the conclusion proved here in prime-power local dimension:
  $\M_d$ must meet every unitary image $U\M_d$.  Panel (b) represents
  the a priori displacement alternative; the figure does not assert
  that this alternative occurs in non-prime-power dimensions.}
  \label{fig:mes-displacement}
\end{figure}
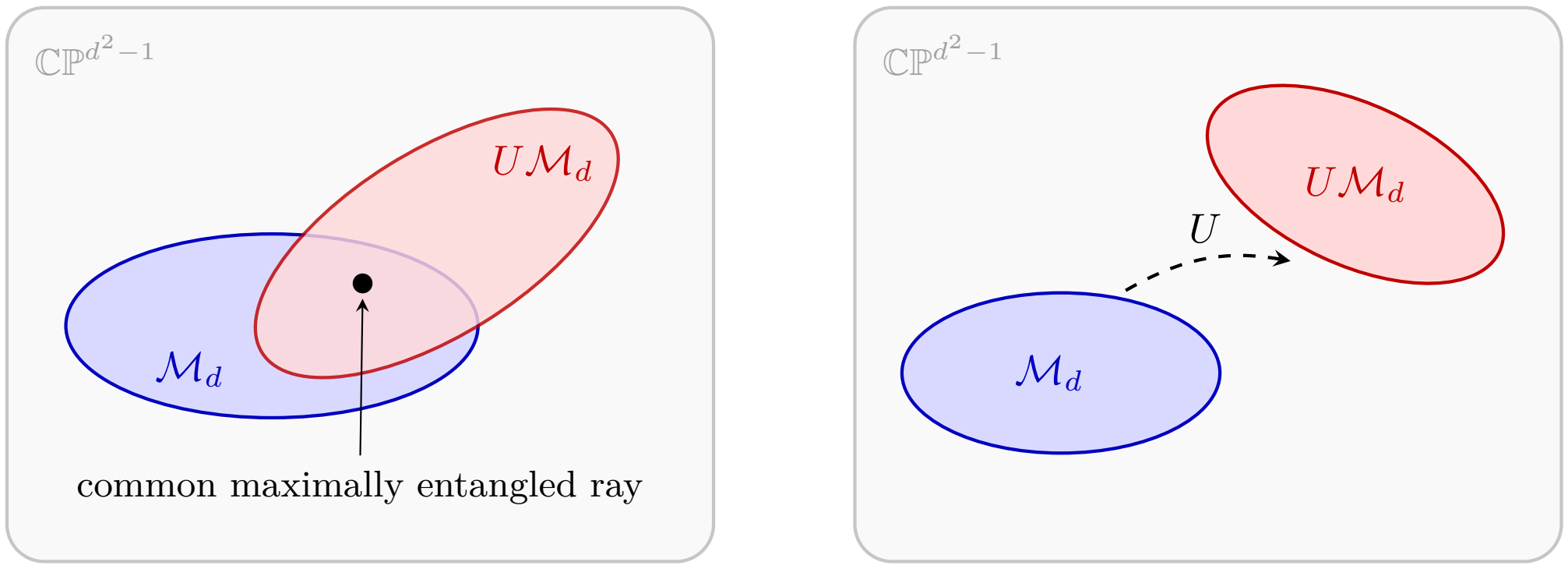

Since pure states are rays, the ambient state space forms a
complex projective space, 
\[
  \mathbb P(\C^d\otimes\C^d)\cong\CP^{d^2-1}.
\]
Condition \eqref{eq:ubb} is equivalent to the intersection statement
\begin{equation}
  \M_d\cap U\M_d\ne\varnothing.
  \label{eq:intersection-question}
\end{equation}
Indeed, an element $[\chi]$ of this intersection has the form
$[\chi]=[U\psi]$ with $[\psi]\in\M_d$, while
$[\chi]\in\M_d$.  By \eqref{eq:tps-mes-locus}, the same intersection
can be read passively as the set of rays that are maximally entangled
for both the standard and the $U$-rotated tensor-product structures.
We call such a ray a \emph{mutually maximally entangled state}: it is maximally
entangled for both tensor-product structures
\cite{PuchalaEtAl}.  In other quantum-information literature, the
equivalent input--output condition is called the
\emph{unitary-times-Bell-is-Bell} (UBB) property
\cite{BrahmachariEtAl}.  Here ``Bell'' is mnemonic: in arbitrary local
dimension the states in question are generally called maximally
entangled states, while \emph{generalized Bell states} refers to the
particular basis introduced in Section~\ref{sec:eigenvector}.
The existence of such a state for every bipartite unitary was
conjectured in \cite{PuchalaEtAl} in the language of mutually maximally entangled
states and Hamiltonian non-displaceability, and later formulated as the
UBB conjecture in \cite{BrahmachariEtAl}.  Theorem~\ref{thm:main}
settles this conjecture for every prime-power local dimension; the
remaining dimensions are not decided here.  The two geometric alternatives are depicted
schematically in Figure~\ref{fig:mes-displacement}.

The symplectic formulation follows from two elementary facts.  First,
\[
  \dim_{\mathbb R}\M_d=d^2-1,
  \qquad
  \dim_{\mathbb R}\CP^{d^2-1}=2(d^2-1).
\]
Second, the restriction of the Fubini--Study symplectic form 
$\omega_{\mathrm{FS}}$ to
$\M_d$ vanishes.  Hence $\M_d$ is a Lagrangian submanifold of
$\CP^{d^2-1}$.  The projective action of $U(d^2)$ is Hamiltonian, so
\eqref{eq:intersection-question} is a Hamiltonian
non-displaceability problem.

The symplectic formulation gives a stronger result than the original
unitary problem.  A projective unitary is only a special Hamiltonian
diffeomorphism of $\CP^{d^2-1}$, whereas the latter class also contains
nonlinear transformations.  Moreover,
$H^1(\CP^{d^2-1};\mathbb R)=0$, so every symplectomorphism symplectically
isotopic to the identity is Hamiltonian \cite{McDuffSalamon}.  Thus the
result below applies to the full identity component of the
symplectomorphism group, not merely to the finite-dimensional projective
unitary subgroup.

The main result is as follows.

\begin{theorem}[Symplectic non-displaceability and the UBB property]
\label{thm:main}
Let $d=p^r$, where $p$ is prime and $r\geq 1$.  Then 
 $\M_d\subset\CP^{d^2-1}$  
is
Hamiltonian non-displaceable: for every Hamiltonian diffeomorphism
$\phi$ of $(\CP^{d^2-1},\omega_{\mathrm{FS}})$,
\[
  \M_d\cap\phi(\M_d)\ne\varnothing .
\]
The same conclusion holds for every symplectomorphism in the identity
component of the symplectomorphism group.  In particular, for every
$U\in U(d^2)$ there is a normalized maximally entangled vector
$\ket{\psi}\in\C^d\otimes\C^d$ such that $U\ket{\psi}$ is also
maximally entangled, or equivalently
$\M_d\cap U\M_d\ne\varnothing$.
\end{theorem}

The proof uses the homogeneous identification
$\M_d\cong\PSU(d)$.  This Lagrangian manifold
is monotone and has minimal
Maslov number, written  $N_{\M_d}=2d$.  If $d=p^r$, the calculations of
Evans--Lekili \cite{EvansLekili} and Smith \cite{SmithCasebook} show
that self-Floer cohomology $HF$ obstructs Hamiltonian displacement,
\begin{equation}
  HF(\M_d,\M_d;\F_p)\neq0.
\end{equation}
We write $HF$ for Floer cohomology with the grading suppressed, since
only its vanishing or non-vanishing is relevant to our argument.
Since the projective transformation induced by $U$ is Hamiltonian,
\eqref{eq:intersection-question} follows.

The logical structure of the argument is
\begin{equation}
\begin{gathered}
  \M_d\cong\PSU(d)\text{is a monotone Lagrangian manifold},
  \qquad N_{\M_d}=2d,\\
  d=p^r
  \ \Longrightarrow\
  HF(\M_d,\M_d;\F_p)\ne0
  \ \Longrightarrow\
  \M_d\text{ is Hamiltonian non-displaceable}\\
  \Longrightarrow\
  \M_d\cap\phi(\M_d)\ne\varnothing
  \quad\text{for every }\phi\in\operatorname{Ham}(\CP^{d^2-1},\omega_{\mathrm{FS}}),
\end{gathered}
\label{eq:proof-structure}
\end{equation}
Projective unitaries form a distinguished finite-dimensional subfamily
of these Hamiltonian diffeomorphisms and give the UBB conclusion.
Each implication, including the terminology used in
\eqref{eq:proof-structure}, is defined below.

For completeness, Section~\ref{sec:floer} explains the single
Floer-theoretic implication used in the proof.  The sphere model and a
compact Morse--Floer dictionary provide intuition; the analytical
construction and the published calculation for $\M_d$ are quoted as
standard inputs.

Before the technical proof, Section~\ref{sec:physics-nondisplaceability}
provides a physics-oriented survey.  Its purpose is to collect
established mathematical non-displaceability results, translate them
into quantum language, and separate that background from the
prime-power result proved in the later sections of this paper.

The paper is organized as follows.  Section~\ref{sec:dictionary}
describes the Lagrangian geometry of $\M_d$.
Section~\ref{sec:physics-nondisplaceability} then gives the
physics-oriented overview, separating classical real-projective
results and known low-dimensional examples from the prime-power result
of this paper.
Section~\ref{sec:floer} reviews the Floer-theoretic obstruction and
proves Theorem~\ref{thm:main}.  Section~\ref{sec:two-qubits} gives an
independent $KAK$ proof for $d=2$, and
Section~\ref{sec:eigenvector} treats explicit Bell-diagonal families.
Section~\ref{sec:discussion} discusses the non-prime-power case and the
non-constructive character of the argument.

\section{The maximally entangled
     Lagrangian manifold  }
\label{sec:dictionary}

\subsection{Projective Hamiltonian formulation}

A nonzero vector and any of its nonzero scalar multiples determine the
same ray.  Thus, for an $N$-dimensional complex Hilbert space
$\Hilb_N$, the pure-state space is
$\mathbb P(\Hilb_N)\cong\CP^{N-1}$.  Fix a normalized representative
$\psi$ of a ray $[\psi]$ and write
$P_\psi=\proj{\psi}$.  For this representative there is a standard
horizontal identification of real vector spaces
\begin{equation}
  T_{[\psi]}\mathbb P(\Hilb_N)
  \cong
  \psi^\perp
  :=\{v\in\Hilb_N:\langle\psi|v\rangle=0\}.
  \label{eq:projective-tangent}
\end{equation}
Indeed, if $[\psi(t)]$ is a curve through $[\psi]$, its tangent vector
is represented by
$(I-P_\psi)\dot\psi(0)\in\psi^\perp$; changing the lift of the curve
only changes its component parallel to $\psi$.  Replacing $\psi$ by a
phase multiple multiplies both horizontal representatives by that
phase, so all inner products below are independent of this choice.

Hermitian operators generate all projective tangent directions.  For
$H=H^\dagger$, let
\begin{equation}
  X_H([\psi])
  :=\left.\frac{d}{dt}\right|_{t=0}[e^{-itH}\psi]
  \quad\longleftrightarrow\quad
  -i\bigl(H-\langle H\rangle_\psi I\bigr)\psi\in\psi^\perp,
  \qquad
  \langle H\rangle_\psi:=\langle\psi|H|\psi\rangle.
  \label{eq:algebra-tangent}
\end{equation}
Conversely, if $v\in\psi^\perp$, then the Hermitian operator
\[
  H_v=i\bigl(\ket{v}\bra{\psi}-\ket{\psi}\bra{v}\bigr)
\]
satisfies $\langle H_v\rangle_\psi=0$ and $-iH_v\psi=v$.  Thus every
vector in $\psi^\perp$ is obtained in this way.
Hence
\[
  T_{[\psi]}\mathbb P(\Hilb_N)
  =\{X_H([\psi]):H=H^\dagger\},
\]
with the understood redundancy that operators acting on $\psi$ by a
scalar generate the zero projective tangent vector.

A \emph{symplectic form} on a smooth manifold $X$ is a closed,
nondegenerate differential $2$-form $\omega$.  Thus, for each
$x\in X$, the value $\omega_x(v,w)$ is an antisymmetric bilinear
pairing of tangent vectors.  Closedness means $d\omega=0$, while
nondegeneracy means that $\omega_x(v,w)=0$ for every $w$ only when
$v=0$.

For clarity, we also fix the musical notation.  Nondegeneracy makes
\begin{equation}
  \omega_x^\flat:T_xX\longrightarrow T_x^*X,
  \qquad
  \omega_x^\flat(v)=\iota_v\omega_x=\omega_x(v,\,\cdot\,),
  \label{eq:symplectic-flat}
\end{equation}
an isomorphism.  Its inverse is the sharp map
$\omega_x^\sharp:T_x^*X\to T_xX$.  We adopt the convention
\begin{equation}
  \iota_{X_f}\omega=df,
  \qquad\text{equivalently}\qquad
  X_f=\omega^\sharp(df),
  \label{eq:Hamiltonian-musical}
\end{equation}
for the Hamiltonian vector field of a function $f$.  We reserve
$\flat$ and $\sharp$ for these musical maps and denote infinitesimal
unitary-action fields by $X_H$ as in \eqref{eq:algebra-tangent}.

We use the normalization of the Fubini--Study metric and form given,
under \eqref{eq:projective-tangent}, by
\begin{equation}
  g_{\mathrm{FS},[\psi]}(v,w)
  =2\operatorname{Re}\langle v|w\rangle,
  \qquad
  \omega_{\mathrm{FS},[\psi]}(v,w)
  =2\operatorname{Im}\langle v|w\rangle.
  \label{eq:FS-horizontal}
\end{equation}
In particular, if
$\Delta_\psi H=H-\langle H\rangle_\psi I$, then its action on the
algebra-generated tangent vectors is
\begin{align}
  \omega_{\mathrm{FS},[\psi]}(X_H,X_G)
  &=2\operatorname{Im}
    \langle\Delta_\psi H\,\psi|\Delta_\psi G\,\psi\rangle \notag\\
  &=\frac{1}{i}\langle\psi|[H,G]|\psi\rangle.
  \label{eq:FS-algebra-pairing}
\end{align}
These phase-independent formulas define the Fubini--Study K\"ahler
structure; in particular, $\omega_{\mathrm{FS}}$ is closed and
nondegenerate \cite{BengtssonZyczkowski,McDuffSalamon}.

For the expectation-value function
\[
  h_H([\psi])
  =\frac{\langle\psi|H|\psi\rangle}
  {\langle\psi|\psi\rangle},
\]
equations \eqref{eq:FS-horizontal} and \eqref{eq:algebra-tangent} give
\begin{equation}
  \iota_{X_H}\omega_{\mathrm{FS}}=dh_H.
  \label{eq:expectation-Hamiltonian}
\end{equation}
Thus $X_H=X_{h_H}$ exactly in the convention
\eqref{eq:Hamiltonian-musical}, and its flow is
$[\psi]\mapsto[e^{-itH}\psi]$.  Consequently, the projective action of
$U(N)$ is Hamiltonian.

A submanifold $L$ of a $2(N-1)$-dimensional symplectic manifold is called
a \emph{Lagrangian manifold} when
\[
  \dim_{\mathbb R}L=N-1
  \qquad\text{and}\qquad
  \omega(v,w)=0
  \quad\text{for all }v,w\in T_xL\text{ and every }x\in L.
\]
Equivalently, $L$ is a maximal-dimensional submanifold on which the
symplectic form vanishes.  On a symplectic surface every embedded curve
is a Lagrangian manifold; in higher dimensions the condition is restrictive.

\subsection[Orbit structure of the maximally entangled locus]
{Orbit structure of $\M_d$}

We now specialize to $N=d^2$ and $\Hilb_N=\C^d\otimes\C^d$.  Fix the
standard maximally entangled state
\[
  \ket{\Phi_d}
  :=\frac{1}{\sqrt d}\sum_{j=0}^{d-1}\ket{jj}
  .
\]
The Schmidt decomposition says that a pure state is maximally
entangled exactly when all its Schmidt coefficients equal
$1/\sqrt d$.  Consequently every maximally entangled state is obtained
from $\ket{\Phi_d}$ by local unitaries.  The local factors may be taken
in $\SU(d)$: multiplying either factor in $U(d)$ by a suitable phase
makes its determinant one, while changing the tensor-product vector
only by an irrelevant overall phase.  Therefore one obtains, 
\begin{equation}
  \M_d
  =
  \bigl\{[(V_A\otimes V_B)\Phi_d]:
  V_A,V_B\in\SU(d)\bigr\}.
  \label{eq:local-orbit}
\end{equation}
The transpose identity
\[
  (V_A\otimes I_d)\ket{\Phi_d}
  =(I_d\otimes V_A^T)\ket{\Phi_d}
\]
shows that the map
\[
  \SU(d)\longrightarrow\M_d,
  \qquad
  W\longmapsto[(I_d\otimes W)\Phi_d],
\]
is surjective.  Its stabilizer at $[\Phi_d]$ is exactly the center
\[
  Z(\SU(d))
  =\{\zeta I_d:\zeta^d=1\}.
\]
Indeed, these scalar $d$th roots of unity fix
the ray.  Conversely, if
$[(I_d\otimes W)\Phi_d]=[\Phi_d]$, comparison of the coefficients in
the standard basis gives $W=\zeta I_d$; since $W\in\SU(d)$,
$\zeta^d=1$.  The orbit--stabilizer theorem therefore gives
\begin{equation}
  \M_d\cong\SU(d)/Z(\SU(d))=\PSU(d).
  \label{eq:Md-PSUd}
\end{equation}
Because a compact Lie-group orbit is an embedded submanifold, this
also establishes the smooth submanifold structure of $\M_d$.

Writing $\operatorname{Herm}_0(d)$ for the real vector space of
traceless Hermitian $d\times d$ matrices, differentiation of the
local-unitary orbit map \eqref{eq:local-orbit} now gives
\begin{equation}
  T_{[\psi]}\M_d
  =
  \left\{
    X_{H_A\otimes I_d+I_d\otimes H_B}([\psi]):
    H_A,H_B\in\operatorname{Herm}_0(d)
  \right\}.
  \label{eq:Md-tangent}
\end{equation}
The generators in \eqref{eq:Md-tangent} need not be unique: elements
of the infinitesimal stabilizer, that is, of the stabilizer Lie
algebra, generate the zero tangent direction.

\begin{example}[Two qubits]\label{ex:bell}
For $d=2$, applying the Pauli operators to one half of
$\ket{\Phi_2}$ gives the four familiar Bell states.  They are four
distinguished points of the much larger manifold
\[
  \M_2\cong\PSU(2)\cong SO(3)\cong\mathbb{RP}^3.
\]
The full set of two-qubit maximally entangled rays is therefore a
three-dimensional continuum.
\end{example}

\subsection{Moment map and the Lagrangian property}

The moment-map description of entanglement used below builds on the
symplectic framework developed in
\cite{SawickiOszmaniecKus,SawickiHuckleberryKus}.

Let $K=\SU(d)\times\SU(d)$ be the local-unitary group, acting by
$V_A\otimes V_B$.  In the Hermitian-generator convention, write an
element of $\mathfrak{su}(d)\oplus\mathfrak{su}(d)$ as
$(-iH_A,-iH_B)$, with
$H_A,H_B\in\operatorname{Herm}_0(d)$.  Under the derived
tensor-product representation it acts on $\Hilb_N$ as
$-iH_{\mathrm{loc}}$, where
\[
  H_{\mathrm{loc}}=H_A\otimes I_d+I_d\otimes H_B,
\]
and its infinitesimal action is $X_{H_{\mathrm{loc}}}$.  A moment map
assigns to each such generator the Hamiltonian function of this
infinitesimal action.  For a normalized representative $\psi$, set
\[
  \rho_A=\Tr_B P_\psi,
  \qquad
  \rho_B=\Tr_A P_\psi.
\]
After identifying the dual Lie algebra with
$\operatorname{Herm}_0(d)\oplus\operatorname{Herm}_0(d)$ by the trace
pairing, the moment map $\mu$  is characterized by
\begin{align}
  \bigl\langle\mu([\psi]),(H_A,H_B)\bigr\rangle_{\mathrm{tr}}
  &:=
  \Tr\!\left(\left(\rho_A-\frac{I_d}{d}\right)H_A\right)
  +
  \Tr\!\left(\left(\rho_B-\frac{I_d}{d}\right)H_B\right) \notag\\
  &=h_{H_{\mathrm{loc}}}([\psi]),
  \label{eq:moment-map-pairing}
\end{align}
where the last equality uses $\Tr H_A=\Tr H_B=0$.  By the exact
Hamiltonian identity \eqref{eq:expectation-Hamiltonian},
\[
  d\bigl\langle\mu,(H_A,H_B)\bigr\rangle_{\mathrm{tr}}
  =\iota_{X_{H_{\mathrm{loc}}}}\omega_{\mathrm{FS}}.
\]
Thus, with no further normalization ambiguity, the moment map is
\begin{equation}
  \mu([\psi])
  =
  \left(
    \rho_A-\frac{I_d}{d},
    \rho_B-\frac{I_d}{d}
  \right).
  \label{eq:moment-map}
\end{equation}
For a pure state on $\C^d\otimes\C^d$, the two reduced states have the
same eigenvalues, counted with multiplicity.  Consequently,
$\rho_A=I_d/d$ if and only if $\rho_B=I_d/d$, and therefore
\[
  \mu^{-1}(0)=\M_d.
\]

\begin{proposition}\label{prop:Lagrangian}
The maximally entangled manifold $\M_d$ is a compact homogeneous
Lagrangian submanifold of
$\CP^{d^2-1}$, diffeomorphic to $\PSU(d)$.
\end{proposition}

\begin{proof}
Equation \eqref{eq:Md-PSUd} identifies $\M_d$ with the compact
homogeneous space $\PSU(d)$.  In particular,
$\dim_{\mathbb R}\M_d=d^2-1$.  This is half of the real dimension of
$\CP^{d^2-1}$.

It remains to prove isotropy.  By \eqref{eq:Md-tangent}, every pair of
tangent vectors to $\M_d$ is generated by local Hermitian operators
\[
  H_{\mathrm{loc}}=H_A\otimes I_d+I_d\otimes H_B,
  \qquad
  G_{\mathrm{loc}}=G_A\otimes I_d+I_d\otimes G_B.
\]
Choose a normalized representative $\psi$ of the point under
consideration.  The explicit Fubini--Study formula
\eqref{eq:FS-algebra-pairing} gives
\begin{align*}
  \omega_{\mathrm{FS}}
  (X_{H_{\mathrm{loc}}},X_{G_{\mathrm{loc}}})
  &=\frac{1}{i}
    \langle\psi|[H_{\mathrm{loc}},G_{\mathrm{loc}}]|\psi\rangle\\
  &=\Tr\!\left(\rho_A\bigl(-i[H_A,G_A]\bigr)\right)
    +\Tr\!\left(\rho_B\bigl(-i[H_B,G_B]\bigr)\right).
\end{align*}
At $[\psi]\in\M_d$ both reduced states equal $I_d/d$, and the trace
of each commutator vanishes.  Therefore, the displayed pairing is zero
for every pair of tangent vectors in $T_{[\psi]}\M_d$.  Hence
$\omega_{\mathrm{FS}}|_{\M_d}=0$; together with the half-dimension
calculation, this proves that $\M_d$ is a Lagrangian manifold.
\end{proof}


\section{Non-displaceability of manifolds in quantum theory}
\label{sec:physics-nondisplaceability}

This section is a physics-oriented bridge placed before the technical
Floer-theoretic development.  It deliberately repeats a few definitions
from the Introduction and Section~\ref{sec:dictionary}, and previews
conclusions whose proofs are given in later sections.  The
real-projective theorem and the cases $N=2,4$ are classical background
and illustrations; the final subsection identifies the external
Floer-theoretic input and the prime-power result established in this
paper.

\subsection{Real quantum states as a Lagrangian manifold}

Fix an orthonormal basis of an $N$-dimensional Hilbert space
$\Hilb_N\cong\C^N$.  Normalized vectors that differ by an overall
phase represent the same pure state, so the pure-state space is
\[
  \mathbb P(\Hilb_N)\cong\CP^{N-1}.
\]
The pure states that admit a representative with real amplitudes in
the chosen basis form the \emph{real locus}
\begin{equation}
  \mathbb{RP}^{N-1}
  :=
  \bigl\{[x]\in\CP^{N-1}:x\in\mathbb R^N\setminus\{0\}\bigr\}.
  \label{eq:real-locus}
\end{equation}
Thus reality is a basis-dependent property of a representative, while
membership in $\mathbb{RP}^{N-1}$ is well defined for the ray: the ray need
only have \emph{some} real representative.

$\mathbb{RP}^{N-1}$ is a Lagrangian manifold in $\CP^{N-1}$.  Indeed,
\[
  \dim_{\mathbb R}\mathbb{RP}^{N-1}=N-1
  =\frac12\dim_{\mathbb R}\CP^{N-1},
\]
and at a real representative $x$, real tangent vectors $v,w$ satisfy
\[
  \omega_{\mathrm{FS}}(v,w)
  =2\operatorname{Im}\langle v|w\rangle=0.
\]
A Hamiltonian transformation \emph{displaces} a Lagrangian manifold $L$ if it
moves $L$ completely away from itself.  Consequently,
non-displaceability means that
\[
  L\cap\phi(L)\ne\varnothing
  \qquad\text{for every Hamiltonian diffeomorphism }\phi .
\]
Every unitary matrix acts projectively on $\CP^{N-1}$ by a Hamiltonian
diffeomorphism, as explained in the preceding
Section~\ref{sec:dictionary}.  The following classical result therefore
has an immediate quantum interpretation.

\begin{theorem}[Givental]\label{thm:Givental-real-projective}
For every $N\geq2$, the standard real projective space
$\mathbb{RP}^{N-1}\subset\mathbb{CP}^{N-1}$ is Hamiltonian
non-displaceable:
\[
  \mathbb{RP}^{N-1}\cap\phi(\mathbb{RP}^{N-1})\ne\varnothing
  \qquad
  \text{for every }\phi\in
  \operatorname{Ham}(\mathbb{CP}^{N-1},\omega_{\mathrm{FS}}).
\]
If the two Lagrangian manifolds intersect transversely, then the stronger bound
\[
  \#\bigl(\mathbb{RP}^{N-1}\cap\phi(\mathbb{RP}^{N-1})\bigr)
  \geq N
\]
holds.
\end{theorem}

The theorem and its intersection bound are due to Givental
\cite{Givental}.  Floer-theoretic treatments of the real-projective
case appear in \cite{OhRealProjective}, while related microlocal
non-displaceability results are developed in \cite{Tamarkin}.

\subsection{A real-input--real-output corollary}

The following is an elementary quantum-language consequence of this
classical theorem.  It is included for exposition and
in the analogy to the 
the prime-power UBB result proved later in the
paper, can be called URR 
({\sl unitary-times-real-is-real -- up to a phase).}

\begin{corollary}[Real states are mapped to real states up to a phase]
\label{cor:real-state}
For every $U\in U(N)$, in any fixed orthonormal basis there exist
normalized pure-state representatives
$\ket{\psi},\ket{\chi}\in\mathbb R^N\subset\C^N$ and a phase
$\alpha\in\mathbb R$ such that
\begin{equation}
  U\ket{\psi}=e^{i\alpha}\ket{\chi}.
  \label{eq:real-to-real}
\end{equation}
\end{corollary}

\begin{proof}
Apply
Theorem~\ref{thm:Givental-real-projective} to the projective
transformation induced by $U$.  Choose
\[
  [z]\in\mathbb{RP}^{N-1}\cap U\mathbb{RP}^{N-1} .
\]
Because $[z]\in\mathbb{RP}^{N-1}$, it has a normalized real representative
$\chi$.  Because $[z]\in U\mathbb{RP}^{N-1}$, there is a normalized real
representative $\psi$ such that $[U\psi]=[\chi]$.  Equality of rays
gives $U\psi=c\chi$ for a nonzero scalar $c$.  Normalization and
unitarity imply $|c|=1$, so $c=e^{i\alpha}$.
\end{proof}

The phase in \eqref{eq:real-to-real} is essential because Givental's
theorem concerns rays, not fixed vector representatives.  For example,
if $U=iI_N$, no nonzero real vectors satisfy $U\psi=\chi$ with
$\chi$ real, whereas \eqref{eq:real-to-real} holds with
$\alpha=\pi/2$.  Changing the sign of either real representative also
shifts $\alpha$ by $\pi$.

\begin{remark}[The linear and symplectic statements]\label{rem:real-KAK}
For the projective-unitary subgroup alone, the same conclusion follows
constructively from the standard Cartan decomposition for the
symmetric pair $U(N)/O(N)$.  Every $U\in U(N)$ admits a factorization
\begin{equation}
  U
  =O_{\mathrm{out}}\,
   \operatorname{diag}(e^{i\theta_1},\ldots,e^{i\theta_N})\,
   O_{\mathrm{in}}^T,
  \qquad
  O_{\mathrm{in}},O_{\mathrm{out}}\in O(N).
  \label{eq:UO-cartandecomposition}
\end{equation}
It follows that there are in fact $N$ orthonormal real input--output
pairs
\[
  \psi_j=O_{\mathrm{in}}e_j,\qquad
  \chi_j=O_{\mathrm{out}}e_j,\qquad
  U\psi_j=e^{i\theta_j}\chi_j .
\]
For completeness, set $S=U^TU$.  The matrix $S$ is symmetric and
unitary.  If $S=A+iB$ with $A,B$ real, then $A$ and $B$ are commuting
real symmetric matrices, so a real orthogonal $O_{\mathrm{in}}$
simultaneously diagonalizes them.  Writing
$O_{\mathrm{in}}^TSO_{\mathrm{in}}=D^2$ and choosing a diagonal
unitary square root $D$, the matrix
$O_{\mathrm{out}}=UO_{\mathrm{in}}D^{-1}$ is both unitary and complex
orthogonal, hence real orthogonal, which proves
\eqref{eq:UO-cartandecomposition}.

The specifically symplectic content of
Theorem~\ref{thm:Givental-real-projective} is substantially stronger:
the intersection survives every Hamiltonian diffeomorphism, including
nonlinear motions for which no matrix factorization such as
\eqref{eq:UO-cartandecomposition} is available.
\end{remark}

\subsection{Special cases: $N=2$ and $N=4$}

These two low-dimensional cases illustrate known consequences of
real-projective non-displaceability.  In particular, the $N=4$
argument recovers the known two-qubit UBB 
result
\cite{PuchalaEtAl,BrahmachariEtAl}.

For $N=2$,
\[
  \mathbb{RP}^1
  \subset\mathbb{CP}^1\cong S^2.
\]
On the Bloch sphere, the real rays form a great circle.  A projective
unitary acts by a rotation, so it sends this circle to another great
circle; the two circles meet in a pair of antipodal points.  This
configuration is illustrated later in
Figure~\ref{fig:floer-sphere}(a), and it is the $N=2$ instance of
Givental's theorem.  For a general Hamiltonian diffeomorphism the image
need not remain a round great circle; the following
Section~\ref{sec:floer} develops the symplectic-area argument that still
forces an intersection.

The case $N=4$ connects the real-state statement to two-qubit
entanglement.  Here $N=4$ is the \emph{global} Hilbert-space dimension,
whereas the local dimension is $d=2$.  Define the Bell states
\[
  \ket{\Phi^\pm}
  =\frac{\ket{00}\pm\ket{11}}{\sqrt2},
  \qquad
  \ket{\Psi^\pm}
  =\frac{\ket{01}\pm\ket{10}}{\sqrt2}.
\]
The associated magic Bell basis is
\begin{equation}
  e_1=\ket{\Phi^+},\qquad
  e_2=i\ket{\Phi^-},\qquad
  e_3=i\ket{\Psi^+},\qquad
  e_4=\ket{\Psi^-},
  \label{eq:magic-Bell-basis}
\end{equation}

These states reappear in the constructive KAK proof in the later
Section~\ref{sec:two-qubits}; see also
\cite{ZhangValaSastryWhaley}.  Let $B$ be the unitary whose columns are
the vectors in \eqref{eq:magic-Bell-basis}.  In this basis the
embedded manifold of maximally entangled two-qubit rays is precisely
the real locus:
\begin{equation}
  \M_2=B(\mathbb{RP}^3)
  \subset\mathbb{CP}^3.
  \label{eq:M2-magic-real-locus}
\end{equation}
To see this explicitly, for real $a_1,\ldots,a_4$ with
$\sum_j a_j^2=1$, the coefficient matrix of
$\sum_j a_je_j$ is
\[
  \frac1{\sqrt2}
  \begin{pmatrix}
    a_1+ia_2 & a_4+ia_3\\
    -a_4+ia_3 & a_1-ia_2
  \end{pmatrix}.
\]
The matrix in parentheses belongs to $\SU(2)$, so the reduced state is
$I_2/2$ and the corresponding two-qubit state is maximally entangled.
Conversely, the same standard parametrization of $\SU(2)$ shows that
every maximally entangled two-qubit ray is obtained in this way.

Abstractly, the same identification reads
\begin{equation}
  \M_2
  \cong U(2)/U(1)_{\mathrm{center}}
  =\PU(2)
  \cong\PSU(2)
  \cong SO(3)
  \cong\mathbb{RP}^3.
  \label{eq:M2-RP3-chain}
\end{equation}
The embedding statement \eqref{eq:M2-magic-real-locus}, not merely the
abstract diffeomorphism in \eqref{eq:M2-RP3-chain}, is what permits
Givental's theorem to be applied.

Indeed, let $G\in U(4)$ be an arbitrary global two-qubit unitary and
apply Corollary~\ref{cor:real-state} to $B^\dagger GB$.  There are
real normalized $x,y\in\mathbb R^4$ and $\alpha\in\mathbb R$ such that
\[
  B^\dagger GBx=e^{i\alpha}y,
  \qquad\text{hence}\qquad
  G(Bx)=e^{i\alpha}By.
\]
By \eqref{eq:M2-magic-real-locus}, both $Bx$ and $By$ are maximally
entangled.  Thus,
for two--qubit system 
Givental's classical theorem recovers the known UBB property
\cite{PuchalaEtAl,BrahmachariEtAl}.
  The later Section~\ref{sec:two-qubits} gives
an independent constructive KAK proof.  The Cartan refinement in
Remark~\ref{rem:real-KAK} moreover yields four orthonormal maximally
entangled input--output pairs.

\subsection{The prime-power result and its mathematical inputs}

The preceding subsections reviewed classical results and the known
two-qubit case.  We now summarize the higher-dimensional result
established in the present paper, distinguishing the external
mathematical input from the conclusion proved in the later sections.

For a bipartite $d\times d$ system the global dimension is $N=d^2$,
and the maximally entangled rays form
\begin{equation}
  \M_d
  \cong U(d)/U(1)_{\mathrm{center}}
  =\PU(d)
  \cong\PSU(d)
  \subset\CP^{d^2-1}.
  \label{eq:physics-Md}
\end{equation}
By Proposition~\ref{prop:Lagrangian}, this is a Lagrangian manifold;
for general quantum-state geometry see
\cite{BengtssonZyczkowski}.  The coincidence
$\M_2=B(\mathbb{RP}^3)$ is exceptional: for $d>2$, the embedded
manifold $\M_d$ is not a real projective space, so Givental's theorem
for $\mathbb{RP}^{N-1}$ does not by itself prove the higher-dimensional
UBB statement.

\paragraph{Known mathematical input.}
The general Floer-theoretic obstruction was developed by Oh
\cite{OhFloer,OhFloerAddendum}.  Earlier results relevant to the
maximally entangled locus include the cases $d=3$ and $d=2^r$ treated
by Iriyeh \cite{Iriyeh}.  The external Floer-theoretic calculation used
below is due to Evans--Lekili and Smith
\cite{EvansLekili,SmithCasebook}: when $d=p^r$ is a prime power,
\[
  HF(\M_d,\M_d;\F_p)\ne0,
\]
for the relevant monotone Lagrangian manifold.

\paragraph{Result proved in this paper.}
In the following Section~\ref{sec:floer}, we combine this input with
the maximally entangled embedding established in
Proposition~\ref{prop:Lagrangian} and Hamiltonian invariance of Floer
cohomology to prove Theorem~\ref{thm:main}.  Thus, for every prime-power
local dimension, $\M_d$ is Hamiltonian non-displaceable.  In quantum
language, for every $G\in U(d^2)$ there exist normalized maximally
entangled states $\psi,\chi$ and a phase $\alpha$ such that
\begin{equation}
  G\ket{\psi}=e^{i\alpha}\ket{\chi}.
  \label{eq:UBB-physics-summary}
\end{equation}
Equivalently, one ray is maximally entangled for both the original
tensor-product structure and the structure transformed by $G$.

\paragraph{Physical translation and relevance.}
These rays were introduced as \emph{mutually maximally entangled states} in
\cite{PuchalaEtAl}; broader geometric background and physical
motivation are given in
\cite{BengtssonZyczkowski,ZyczkowskiEuler}.  The equivalent name
\emph{unitary-times-Bell-is-Bell} and numerical evidence for qutrit
gates appear in \cite{BrahmachariEtAl}.  The same work relates the
problem to dual-unitary gates and their operator-Schmidt structure.
Related maximal-entanglement-preserving structures also occur in
generalized transposition maps \cite{LieKim}.  These connections
explain why symplectic non-displaceability constrains quantum gates,
although the Floer-theoretic proof of Theorem~\ref{thm:main}, given in
the following section, is non-constructive.

Finally, the prime-power hypothesis is a condition under which the
particular Floer invariant used here is known to be nonzero.  Its
vanishing in other dimensions does not imply that $\M_d$ is
displaceable, so neither the UBB conjecture nor its stronger
Hamiltonian form is refuted for composite non-prime-power $d$.  This
limitation of the method and the remaining non-prime-power case are
discussed further in the later Section~\ref{sec:discussion}.


\section{Floer-theoretic non-displaceability}
\label{sec:floer}

The proof of Theorem~\ref{thm:main} uses one standard consequence of
Lagrangian Floer theory: a compact Lagrangian manifold with nonzero self-Floer
cohomology cannot be moved off itself by a Hamiltonian transformation.
We explain this consequence through one elementary calculation on a
sphere and then quote the result needed for $\M_d$.  No analytic
construction of Floer cohomology is required for the proof.

\subsection{The spherical model}

A Hamiltonian diffeomorphism is the endpoint of a smooth motion
$\phi_t$ generated by a possibly time-dependent Hamiltonian function.
The essential property for the argument is
\begin{equation}
  \phi_t^*\omega=\omega.
  \label{eq:Hamiltonian-preserves-omega}
\end{equation}
Hamiltonian motion preserves the symplectic form.

This form supplies a notion of area in any symplectic manifold
$(X,\omega)$.  If $u:\Sigma\to X$ maps an oriented two-dimensional
surface into $X$, its \emph{symplectic area} is
\begin{equation}
  \operatorname{Area}_{\omega}(u)
  :=\int_{\Sigma}u^*\omega.
  \label{eq:symplectic-area}
\end{equation}
When $u$ is an embedding, we also write
$\operatorname{Area}_{\omega}(u(\Sigma))$ for the same integral.
For a general oriented surface this integral is a signed area; when
$u^*\omega$ is positive, it is an ordinary positive area.

This area is always two-dimensional, regardless of the dimension of
$X$, because $\omega$ is a $2$-form.  If
$\dim_{\mathbb R}X=2n$ and $L\subset X$ is an $n$-dimensional
Lagrangian manifold, the symplectic area is still measured only on
two-dimensional surfaces; it is not the $n$-dimensional volume of
$L$.  Thus, in a six-dimensional $X$ with three-dimensional
Lagrangian manifolds, the relevant area remains a two-dimensional integral
$\int_\Sigma\omega$.  On the sphere the surfaces are visible as
hemispheres or lunes.  In higher dimensions they need not be regions
cut out of the ambient manifold, but their area is defined by exactly
the same integral.
The Lagrangian condition $\omega|_L=0$ says that $\omega$ vanishes on
pairs of tangent vectors to $L$, not that $L$ has zero ordinary
three-dimensional volume.  Such a volume requires a metric; the
ambient symplectic volume form is instead $\omega^n/n!$.

Equation~\eqref{eq:Hamiltonian-preserves-omega} and change of variables
give, for an embedded surface $\Sigma$,
\begin{equation}
  \operatorname{Area}_{\omega}\bigl(\phi_t(\Sigma)\bigr)
  =\int_{\phi_t(\Sigma)}\omega
  =\int_{\Sigma}\phi_t^*\omega
  =\int_{\Sigma}\omega.
  \label{eq:Hamiltonian-preserves-area}
\end{equation}
Thus the invariant in the following argument is not length, angle, or
roundness, but the integral of $\omega$ over a surface.

A Lagrangian manifold $L\subset X$ is called \emph{Hamiltonian displaceable} if
there is a Hamiltonian diffeomorphism $\phi$ for which
\[
  L\cap\phi(L)=\varnothing.
\]
Otherwise it is \emph{Hamiltonian non-displaceable}.
Section~\ref{sec:dictionary} showed that projective unitary transformations
are Hamiltonian, so this is precisely the class of motions relevant to
the intersection $\M_d\cap U\M_d$.

The basic model is
\[
  \CP^1\cong S^2.
\]
Here the Fubini--Study form is a positive multiple of the ordinary area
form, so symplectic area agrees with ordinary spherical area up to an
overall normalization.  Every embedded curve is a Lagrangian manifold.  Let
$L_0$ be a great circle, let $H_+$ and $H_-$ be the two closed
hemispheres it bounds, and set
\[
  A:=\operatorname{Area}_{\omega}(S^2).
\]
Then
\begin{equation}
  \operatorname{Area}_{\omega}(H_+)
  =\operatorname{Area}_{\omega}(H_-)=\frac{A}{2}.
  \label{eq:hemisphere-area}
\end{equation}
For a Hamiltonian diffeomorphism $\phi$, set
$L_1=\phi(L_0)$ and $D_\pm=\phi(H_\pm)$.  The two discs $D_+$ and
$D_-$ are bounded by $L_1$, and area preservation gives
\begin{equation}
  \operatorname{Area}_{\omega}(D_+)
  =\operatorname{Area}_{\omega}(D_-)=\frac{A}{2}.
  \label{eq:moved-hemisphere-area}
\end{equation}

Suppose, for contradiction, that $L_1$ were disjoint from $L_0$.
Because $L_1$ is connected, it would lie entirely inside one of the
two open hemispheres, say $\operatorname{int}(H_+)$.  It would bound
there a closed disc $D$ compactly contained in that hemisphere.  The
omitted collar has positive symplectic area, so
\begin{equation}
  \operatorname{Area}_{\omega}(D)
  <\operatorname{Area}_{\omega}(H_+)=\frac{A}{2}.
  \label{eq:displaced-disc-too-small}
\end{equation}
But $D$ is one of the two discs $D_+$ and $D_-$ bounded by $L_1$, and
\eqref{eq:moved-hemisphere-area} says that its area must equal $A/2$.
This is the contradiction depicted in
Figure~\ref{fig:floer-sphere}(b).  Hence a great circle cannot be
Hamiltonianly displaced from itself.  The shape of $L_1$ may change
under the motion; the obstruction comes solely from preservation of
the symplectic areas of the two discs it bounds.

\begin{figure}[htbp]
\centering
\begin{tikzpicture}[font=\small]
  \begin{scope}[shift={(-3.25,0)}]
    \shade[ball color=blue!8,opacity=0.60] (0,0) circle (1.65);
    \draw[gray!30,dashed] (-1.65,0)
      arc[start angle=180,end angle=360,x radius=1.65,y radius=0.34];
    \draw[gray!30] (1.65,0)
      arc[start angle=0,end angle=180,x radius=1.65,y radius=0.34];
    \draw[gray!65,thick] (0,0) circle (1.65);

    \draw[red!75!black,very thick] (-1.65,0)--(1.65,0);

    \draw[blue!70!black,very thick,dashed,samples=80,smooth,
      variable=\t,domain=-90:90]
      plot ({1.65*cos(50)*cos(\t)},{1.65*sin(\t)});
    \draw[blue!70!black,very thick,samples=80,smooth,
      variable=\t,domain=90:270]
      plot ({1.65*cos(50)*cos(\t)},{1.65*sin(\t)});

    \fill ({-1.65*cos(50)},0) circle (2.2pt)
      node[below left] {$p$};
    \fill ({1.65*cos(50)},0) circle (2.2pt)
      node[above right] {$q$};
    \node[red!75!black] at (1.35,-0.20) {$L_0$};
    \node[blue!70!black] at (-0.62,1.38) {$L_1$};
  \end{scope}

  \begin{scope}[shift={(3.25,0)}]
    \shade[ball color=blue!8,opacity=0.60] (0,0) circle (1.65);
    \begin{scope}
      \clip (0,0) circle (1.65);
      \fill[orange!18,opacity=0.48]
        (-1.65,0) rectangle (1.65,1.65);
    \end{scope}
    \draw[gray!65,thick] (0,0) circle (1.65);
    \draw[red!75!black,very thick] (-1.65,0)--(1.65,0);
    \node[red!75!black,below right] at (1.03,0) {$L_0$};
    \node[orange!55!black] at (-1.28,1.28) {$H_+$};

    \path[fill=violet!28,draw=blue!70!black,very thick]
      (-0.82,0.66)
      .. controls (-0.75,1.22) and (0.55,1.32) .. (0.84,0.87)
      .. controls (1.04,0.52) and (0.51,0.25) .. (0.02,0.31)
      .. controls (-0.50,0.28) and (-0.93,0.40) .. (-0.82,0.66);
    \node at (0,0.72) {$D$};
    \node[blue!70!black,anchor=west] at (0.66,1.39)
      {$L_1=\phi(L_0)$};
    \draw[blue!70!black,->] (0.88,1.28)--(0.69,1.08);

    \node[align=center,font=\scriptsize,draw=red!70!black,thick,
      fill=white,rounded corners=2pt,inner sep=3pt,
      anchor=north,text width=5.1cm]
      (area-contradiction) at (0,-1.95)
      {$D\subset H_+\;\Rightarrow\;
       \operatorname{Area}_{\omega}(D)<A/2$\\[-1pt]
       $D=\phi(H_\pm)\;\Rightarrow\;
       \operatorname{Area}_{\omega}(D)=A/2$\\[-1pt]
       \textbf{contradiction}};
    \draw[red!55!black,thin,->]
      (0,-1.68)--(area-contradiction.north);
  \end{scope}

  \node[align=center,anchor=north]
    at ([xshift=-6.5cm,yshift=+3mm]area-contradiction.south)
    {(a)  Two great circles cross on $S^2$.};
  \node[align=center,anchor=north]
    at ([xshift=-6.9cm,yshift=-3mm]area-contradiction.south){
    In other parlance: 
    $\mathbb{RP}^1$
     is nondisplaceable in
       $\mathbb{CP}^1$.
    };
  \node[align=center,anchor=north]
    at ([yshift=-3mm]area-contradiction.south)
    {(b) A hypothetical disjoint image.};
\end{tikzpicture}
\caption{Symplectic-area obstruction on the sphere.  Panel (a) shows
a rotational Hamiltonian image of $L_0$, which still meets $L_0$ at
the antipodal points $p$ and $q$.  Panel (b) shows the hypothetical
disjoint case.  The loop $L_1=\phi(L_0)$ would lie in a hemisphere and
bound there a disc $D$ with area less than $A/2$, where
$A=\operatorname{Area}_{\omega}(S^2)$.  Yet $D$ is one of the images
$\phi(H_\pm)$, so preservation of symplectic area requires its area to
equal $A/2$.  The depicted configuration is therefore impossible.}
\label{fig:floer-sphere}
\end{figure}
\FloatBarrier

The hemisphere proof is special to the sphere: a loop divides $S^2$
into an inside and an outside, whereas a higher-dimensional
Lagrangian manifold generally does not divide its ambient manifold in this
way.  Floer cohomology is useful because it turns the visible sphere
argument into an intersection invariant that continues to make sense
without an inside or an outside.  We explain only its elementary
sphere calculation.

\subsection{What Floer cohomology records on the sphere}

Return to Figure~\ref{fig:floer-sphere}(a), and choose $L_1$ to be a
nontrivial rotation of the great circle $L_0$.  This is merely a
convenient configuration for a calculation.  The two circles visibly
intersect at the antipodal points $p$ and $q$; no claim about every
Hamiltonian image has yet been made.

The Floer calculation starts by attaching one formal symbol to each
visible intersection.  Thus its starting space is simply
\[
  \F_2\langle p,q\rangle,
\]
Here $\F_2=\{0,1\}$ is the field with two elements, and
$\F_2\langle p,q\rangle$ denotes the two-dimensional vector space over
$\F_2$ with basis $p,q$.  Its elements are $0,p,q,p+q$, with coefficients
added modulo $2$.
The two circles divide the sphere into four \emph{lunes}: a lune is
just a curved region bounded by one arc of $L_0$ and one arc of $L_1$,
with endpoints $p$ and $q$.

Figure~\ref{fig:great-circle-floer-count} displays the entire
calculation directly on the sphere, redrawn with $p$ and $q$ at the
poles.

\begin{figure}[htbp]
\centering
\begin{tikzpicture}[font=\small,>=stealth]
  \begin{scope}[shift={(-3.05,0)}]
    \coordinate (pS) at (0,1.72);
    \coordinate (qS) at (0,-1.72);

    \shade[ball color=blue!7,opacity=0.45] (0,0) circle (1.72);
    \fill[orange!22,opacity=0.72] (0,0) circle (1.72);

    \path[fill=green!25]
      (pS) .. controls (-1.78,1.02) and (-1.78,-1.02) .. (qS)
      .. controls (-0.78,-1.02) and (-0.78,1.02) .. (pS) -- cycle;
    \path[fill=orange!32]
      (pS) .. controls (-0.78,1.02) and (-0.78,-1.02) .. (qS)
      .. controls (0.78,-1.02) and (0.78,1.02) .. (pS) -- cycle;
    \path[fill=green!25]
      (pS) .. controls (0.78,1.02) and (0.78,-1.02) .. (qS)
      .. controls (1.78,-1.02) and (1.78,1.02) .. (pS) -- cycle;

    \draw[gray!70,thick] (0,0) circle (1.72);
    \draw[red!75!black,very thick,dashed]
      (pS) .. controls (-1.78,1.02) and (-1.78,-1.02) .. (qS);
    \draw[blue!70!black,very thick]
      (pS) .. controls (-0.78,1.02) and (-0.78,-1.02) .. (qS);
    \draw[red!75!black,very thick]
      (pS) .. controls (0.78,1.02) and (0.78,-1.02) .. (qS);
    \draw[blue!70!black,very thick,dashed]
      (pS) .. controls (1.78,1.02) and (1.78,-1.02) .. (qS);

    \draw[green!45!black,very thick,->]
      (-1.02,0.58)--(-1.02,-0.58);
    \draw[green!45!black,very thick,->]
      (1.02,0.58)--(1.02,-0.58);
    \draw[orange!70!black,very thick,->]
      (0,-0.58)--(0,0.58);
    \draw[orange!70!black,very thick,->]
      (-1.49,-0.55)--(-1.49,0.55);

    \fill (pS) circle (2.3pt) node[above] {$p$};
    \fill (qS) circle (2.3pt) node[below] {$q$};
    \node[blue!70!black] at (-0.53,1.25) {$L_1$};
    \node[red!75!black] at (0.53,1.25) {$L_0$};
  \end{scope}

  \begin{scope}[shift={(3.15,0)}]
    \node[align=left,draw=gray!60,thick,rounded corners=3pt,
      fill=gray!4,inner sep=8pt,text width=5.15cm] at (0,0.05)
      {\textcolor{green!40!black}{Two green lunes:}
       $p\to q$, area $a$ each.\\[5pt]
       \textcolor{orange!75!black}{Two orange lunes:}
       $q\to p$, area $b$ each.\\[8pt]
       Over $\F_2$, two is even, hence zero:\\[2pt]
       \hfill$\partial p=\partial q=0$.\hfill\mbox{}\\[6pt]
       \centering\textbf{Both $p$ and $q$ survive.}\par};
  \end{scope}
\end{tikzpicture}
\caption{The sphere-only 
{\color{blue} illustrative}
calculation, redrawn with $p$ and $q$ at the
poles.  The two great circles cut the sphere into four lunes.  The
green pair runs from $p$ to $q$ and has area $a$; the orange pair runs
from $q$ to $p$ and has area $b$.  Each direction contributes twice,
hence zero modulo $2$, so $p$ and $q$ survive.  The outer orange lune
lies behind the sphere and appears at both edges.}
\label{fig:great-circle-floer-count}
\end{figure}

In the standard sphere calculation, two lunes connect $p$ to $q$,
while the other two connect $q$ to $p$.  Here $\partial$ is the Floer
differential.  In this example, $\partial p$ is the formal sum of the
other endpoints of the lunes running from $p$, counted modulo $2$; it is not
the geometric boundary of a region associated with $p$.  Thus only
whether the number of lunes is odd or even matters:
\[
  1+1=0 \qquad \text{in } \F_2.
\]
Each lune from $p$ to $q$ contributes one copy of the symbol $q$ to
$\partial p$.  Since there are two such lunes, their contributions add
to zero:
\[
  \partial p=q+q=0.
\]
Similarly, the two lunes from $q$ to $p$ contribute
\[
  \partial q=p+p=0.
\]
Thus the counting rule $\partial$ vanishes on both intersection
symbols.  Neither $p$ nor $q$ is cancelled, so both survive in Floer
cohomology.  Consequently,
\[
  HF(L_0,L_1;\F_2)
  =\F_2\langle p,q\rangle
  \ne 0.
\]
Here the right-hand side simply means that the resulting invariant has
two linearly independent classes, represented by the two intersection points.
The standard Floer theory used for this sphere example is well defined
over $\F_2$; see \cite{OhFloerAddendum}.

There is no circular assumption of intersection.  We first compute
Floer cohomology for one convenient rotation
$L_1=\psi(L_0)$, where the intersections $p$ and $q$ are visible.
Floer theory then says that, while $L_0$ is kept fixed, the resulting
cohomology is unchanged when the second curve $L_1$ is moved by a
Hamiltonian motion \cite{OhFloer}. Therefore, for any Hamiltonian image $\phi(L_0)$,
\[
  HF(L_0,\phi(L_0);\F_2)
  \cong HF(L_0,L_1;\F_2)\ne0.
\]
If $\phi(L_0)$ were disjoint from $L_0$, there would be no intersection
symbols at all, so the left-hand side would be zero.  This
contradiction proves that the curves must intersect.  The value of the
example is precisely this: a count made in an easy picture survives
every allowed deformation and rules out the hard-to-see disjoint
picture.

In higher dimensions the lunes are no longer visible pieces into
which two Lagrangian manifolds divide the ambient space.  Floer theory replaces
the elementary hemisphere argument by the same kind of invariant
conclusion.  The sphere calculation above is the geometric model; the
general construction is used below only through the following
implication.

The notation $HF(L,L)$ means that the second copy is first moved by a
small Hamiltonian perturbation so that the intersections can be
counted, exactly as $L_0$ was replaced by the rotated circle $L_1$ in
the sphere picture.

\begin{proposition}[Floer obstruction]\label{prop:floer-obstruction}
Let $L$ be a compact Lagrangian manifold for which self-Floer cohomology is
defined and unchanged under Hamiltonian motions.  If
\[
  HF(L,L;\Bbbk)\ne0,
\]

for some field $\Bbbk$
then $L\cap\phi(L)\ne\varnothing$ for every Hamiltonian
diffeomorphism $\phi$.
\end{proposition}

\begin{proof}
Hamiltonian invariance gives
\[
  HF(L,\phi(L);\Bbbk)
  \cong HF(L,L;\Bbbk).
\]
If $L$ and $\phi(L)$ were disjoint, there would be no intersection
symbols, so its Floer cohomology would be zero, contradicting the
assumption.
\end{proof}

In short,
\begin{equation}
  HF(L,L;\Bbbk)\ne0
  \quad\Longrightarrow\quad
  L\text{ is Hamiltonian non-displaceable}.
  \label{eq:HF-obstruction}
\end{equation}
This is the only general Floer-theoretic implication used below
\cite{OhFloer}.

\FloatBarrier

\subsection[The Floer input for the maximally entangled locus]
{The Floer input for $\M_d$}

The embedded submanifold
\[
  \M_d\cong\PSU(d)\cong\PU(d)
  \subset\CP^{d^2-1}
\]
is a monotone Lagrangian manifold.  Here monotonicity is a property of this
particular Lagrangian embedding, not merely of the abstract group
$\PU(d)$.  It is a technical condition that allows its self-Floer
cohomology to be defined in the standard framework.  We will not need
its definition or the details of the construction.

The required computation is the following consequence of
\cite[Example~7.2.3]{EvansLekili} and
\cite[Theorem~4.11]{SmithCasebook}.

\begin{theorem}[Evans--Lekili; Smith]\label{thm:wide-narrow}
Let $\Bbbk$ be a field of positive characteristic $p$, where $p$ is
prime.  Then the following statements hold.
\begin{enumerate}
\item If $d$ is a power of $p$, then
\[
  HF(\M_d,\M_d;\Bbbk)
  \cong H^*(\M_d;\Bbbk)
  \ne 0.
\]

\item If $p$ does not divide $d$, then
\[
  HF(\M_d,\M_d;\Bbbk)=0.
\]
\end{enumerate}
Moreover, if $d$ is not a prime power, then
\[
  HF(\M_d,\M_d;\Bbbk)=0
\]
over every coefficient field $\Bbbk$.
\end{theorem}

Only the first part is needed for Theorem~\ref{thm:main}.  The
remaining statements explain the limitation of this particular Floer
obstruction.  They do not show that $\M_d$ is displaceable whenever
the Floer cohomology vanishes: a vanishing invariant simply gives no
answer.

\subsection{Proof of Theorem~\ref{thm:main}}

\begin{proof}[Proof of Theorem~\ref{thm:main}]
Let $d=p^r$ and take coefficients in $\F_p$.  By
Theorem~\ref{thm:wide-narrow},
\[
  HF(\M_d,\M_d;\F_p)
  \cong
  H^*(\M_d;\F_p)
  \ne0.
\]
Proposition~\ref{prop:floer-obstruction} therefore shows that $\M_d$
is Hamiltonian non-displaceable.  Thus
\[
  \M_d\cap\phi(\M_d)\ne\varnothing
\]
for every Hamiltonian diffeomorphism $\phi$.  Since
$H^1(\CP^{d^2-1};\mathbb R)=0$, every symplectomorphism in the identity
component is Hamiltonian, which proves the symplectic assertion.

Now let $U\in U(d^2)$.  As shown in
Section~\ref{sec:dictionary}, in particular
\eqref{eq:expectation-Hamiltonian}, the induced transformation
$[\psi]\mapsto[U\psi]$ is Hamiltonian.  Hence
\[
  \M_d\cap U\M_d\ne\varnothing.
\]
Choose $[\chi]$ in this intersection.  Since $[\chi]\in U\M_d$, there
is $[\psi]\in\M_d$ with $[\chi]=[U\psi]$; since
$[\chi]\in\M_d$, the output is also maximally entangled.  Thus both
$\psi$ and $U\psi$ are maximally entangled, as claimed.
\end{proof}

\section{Two qubits: an explicit KAK proof}
\label{sec:two-qubits}

Theorem~\ref{thm:main} includes $d=2$, but in this dimension the geometry
has an elementary and constructive gate-theoretic explanation.  This
section defines all ingredients of that argument explicitly.  A qubit
has state space $\C^2$ with computational basis
\[
  \ket0=\begin{pmatrix}1\\0\end{pmatrix},
  \qquad
  \ket1=\begin{pmatrix}0\\1\end{pmatrix},
  \qquad
  \ket{ab}:=\ket a\otimes\ket b.
\]

\paragraph{Local gates and entanglement.}
A two-qubit unitary is \emph{local} if it has the form
$k_A\otimes k_B$, so it acts separately on the two qubits.  Up to
irrelevant scalar phases, its factors may be taken in $\SU(2)$.  We
therefore write
\[
K_{\mathrm{loc}}
:=\{k_A\otimes k_B:k_A,k_B\in\SU(2)\}\subset\SU(4)
\]
for the image of the local-unitary group in $\SU(4)$.  This image is
isomorphic to
\[
  \frac{\SU(2)\times\SU(2)}
       {\{(I_2,I_2),(-I_2,-I_2)\}},
\]
because the two displayed pairs form precisely the kernel of the map
$(k_A,k_B)\mapsto k_A\otimes k_B$.
Local gates do
not change the amount of bipartite entanglement.  Indeed, if
$\ket{\psi'}=(k_A\otimes k_B)\ket\psi$, then the reduced state obeys
\begin{equation}
  \rho_A(\psi')=k_A\rho_A(\psi)k_A^\dagger.
  \label{eq:local-reduced-state}
\end{equation}
Conjugation preserves eigenvalues, so $\rho_A(\psi')$ and
$\rho_A(\psi)$ have the same spectrum, equivalently the same Schmidt
coefficients.  In particular, a local gate sends every maximally
entangled state to another maximally entangled state.

\paragraph{The Pauli matrices and the Cartan core.}
The three Pauli matrices are
\begin{equation}
  \sigma_x=
  \begin{pmatrix}0&1\\1&0\end{pmatrix},
  \qquad
  \sigma_y=
  \begin{pmatrix}0&-i\\ i&0\end{pmatrix},
  \qquad
  \sigma_z=
  \begin{pmatrix}1&0\\0&-1\end{pmatrix}.
  \label{eq:Pauli-matrices}
\end{equation}
They are Hermitian and unitary, and each has eigenvalues $\pm1$.
The two-qubit KAK, or Cartan, decomposition states that every
$U\in\SU(4)$ can be written as
\begin{equation}
  U=(k_1\otimes k_2)\,
  A(c_1,c_2,c_3)\,
  (k_3\otimes k_4),
  \label{eq:KAK}
\end{equation}
where $k_j\in\SU(2)$ and the parameters $c_1,c_2,c_3$ are real.  The
Cartan, or canonical nonlocal, core is
\begin{equation}
  A(c_1,c_2,c_3)
  =
  \exp\!\left[
    i\left(
      c_1\sigma_x\otimes\sigma_x
      {}+c_2\sigma_y\otimes\sigma_y
      {}+c_3\sigma_z\otimes\sigma_z
    \right)
  \right].
  \label{eq:Cartan-part}
\end{equation}
The name KAK records the
order ``local--Cartan--local'': the two outer factors lie in
$K_{\mathrm{loc}}$, while the middle factor belongs to the commuting
Cartan family $A$.  The decomposition is not unique, but only existence is needed
here.  This is the standard separation of a two-qubit gate into local
operations and its nonlocal content
\cite{KhanejaBrockettGlaser,ZhangValaSastryWhaley}.
Signs and factors of $1/2$ in the exponential vary among conventions;
they are absorbed here into the real parameters $c_j$.  Since each
$\sigma_j\otimes\sigma_j$ is Hermitian and traceless, the operator $A$
in \eqref{eq:Cartan-part} is unitary and has determinant one.

Physically, $A$ is the evolution generated by an anisotropic
two-qubit interaction, where physicists often abbreviate
$\sigma_x\otimes\sigma_x$, $\sigma_y\otimes\sigma_y$, and
$\sigma_z\otimes\sigma_z$ as $XX$, $YY$, and $ZZ$.  The surrounding
single-qubit rotations cannot change entanglement, while the Bell states
diagonalize this interaction.

The three Pauli products in \eqref{eq:Cartan-part} commute.  To see the
double cancellation responsible for this fact, note that distinct
Pauli matrices anticommute: $\sigma_j\sigma_k=-\sigma_k\sigma_j$ for
$j\ne k$.  Hence
\[
 (\sigma_j\otimes\sigma_j)(\sigma_k\otimes\sigma_k)
 =(\sigma_j\sigma_k)\otimes(\sigma_j\sigma_k)
 =(\sigma_k\sigma_j)\otimes(\sigma_k\sigma_j).
\]
They can therefore be diagonalized simultaneously.

\paragraph{The Bell eigenbasis.}
Their common eigenbasis is the Bell basis
\[
  \ket{\Phi^\pm}
  =\frac{\ket{00}\pm\ket{11}}{\sqrt2},
  \qquad
  \ket{\Psi^\pm}
  =\frac{\ket{01}\pm\ket{10}}{\sqrt2}.
\]
These four vectors are orthonormal.  They are also maximally entangled:
tracing out either qubit gives $I_2/2$, or equivalently each displayed
vector already has two equal Schmidt coefficients $1/\sqrt2$.
The simultaneous eigenvalues are
\[
\begin{array}{c@{\qquad}ccc}
\toprule
\text{state}
&\sigma_x\otimes\sigma_x
&\sigma_y\otimes\sigma_y
&\sigma_z\otimes\sigma_z\\
\midrule
\ket{\Phi^+}&+1&-1&+1\\
\ket{\Phi^-}&-1&+1&+1\\
\ket{\Psi^+}&+1&+1&-1\\
\ket{\Psi^-}&-1&-1&-1\\
\bottomrule
\end{array}
\]
For example, direct application of the matrices in
\eqref{eq:Pauli-matrices} gives
$XX\ket{\Phi^+}=\ket{\Phi^+}$,
$YY\ket{\Phi^+}=-\ket{\Phi^+}$, and
$ZZ\ket{\Phi^+}=\ket{\Phi^+}$; the other rows follow in exactly the
same way.  Consequently the first row means
$A\ket{\Phi^+}=e^{i(c_1-c_2+c_3)}\ket{\Phi^+}$.  In full,
\begin{align*}
  \lambda_{\Phi^+}&=c_1-c_2+c_3,&
  \lambda_{\Phi^-}&=-c_1+c_2+c_3,\\
  \lambda_{\Psi^+}&=c_1+c_2-c_3,&
  \lambda_{\Psi^-}&=-c_1-c_2-c_3,
\end{align*}
where $A\ket B=e^{i\lambda_B}\ket B$.  Thus the nonlocal core is
diagonal in a basis consisting entirely of maximally entangled vectors.

\begin{proposition}\label{prop:two-qubit}
For every $U\in U(4)$ there is a two-qubit maximally entangled state
$\ket{\psi}$ such that $U\ket{\psi}$ is maximally entangled.
\end{proposition}

\begin{proof}
Choose a unit-modulus scalar $\eta$ such that
$\eta^4=(\det U)^{-1}$.  Then
$\widetilde U=\eta U\in\SU(4)$, and $U$ and $\widetilde U$ differ only
by a global phase.  They therefore have exactly the same action on rays
and the same entanglement properties.  Apply \eqref{eq:KAK} to
$\widetilde U$ and
choose any Bell state $\ket B$.  Since it is an eigenvector of the
Cartan part,
\[
  A\ket B=e^{i\lambda_B}\ket B.
\]
Set $\ket{\psi}=(k_3\otimes k_4)^\dagger\ket B$.  Reading the circuit
from right to left makes the construction transparent:
\[
  \ket\psi
  \xmapsto{k_3\otimes k_4}\ket B
  \xmapsto{A}e^{i\lambda_B}\ket B
  \xmapsto{k_1\otimes k_2}
  e^{i\lambda_B}(k_1\otimes k_2)\ket B.
\]
The input is maximally entangled by
\eqref{eq:local-reduced-state}, and so is the last vector.  Therefore
\[
  \widetilde U\ket\psi
  =e^{i\lambda_B}(k_1\otimes k_2)\ket B
\]
is maximally entangled.  Since
$U\ket\psi=\eta^{-1}\widetilde U\ket\psi$, the same statement holds for
$U$.
\end{proof}

Given a KAK decomposition, the proof yields the four orthonormal
solution inputs
\[
  \ket{\psi_B}=(k_3\otimes k_4)^\dagger\ket B,
  \qquad
  B\in\{\Phi^+,\Phi^-,\Psi^+,\Psi^-\}.
\]
Thus, in the two-qubit case,
the result is not only existential: the right local factor in the
decomposition explicitly tells us which inputs to use.  The
Floer-theoretic proof establishes existence in every prime-power
dimension but does not determine an intersection point for a prescribed
unitary.

\section{A maximally entangled eigenvector criterion}
\label{sec:eigenvector}

The argument used in the two-qubit case admits the following
dimension-independent formulation.  Equation
\eqref{eq:local-reduced-state} holds without change in local dimension
$d$: pre- and post-composition by local gates cannot alter Schmidt
coefficients.  The only nontrivial step is therefore to find a
maximally entangled vector that the middle operator changes by a phase
alone.

\begin{lemma}[Maximally entangled eigenvector criterion]
\label{lem:eigenvector}
Suppose $U\in U(d^2)$ can be written as
\[
  U=(u_1\otimes u_2)\,A\,(v_1\otimes v_2),
\]
where $A\in U(d^2)$ and
$u_1,u_2,v_1,v_2\in U(d)$.  Thus $u_1\otimes u_2$ and
$v_1\otimes v_2$ are local gates on $\C^d\otimes\C^d$.  If $A$ has a
maximally entangled eigenvector $\ket B$, then
\[
  \M_d\cap U\M_d\ne\varnothing.
\]
\end{lemma}

\begin{proof}
Let $\ket{\psi}=(v_1\otimes v_2)^\dagger\ket{B}$.  It is maximally
entangled.  If $A\ket{B}=e^{i\theta}\ket{B}$, then
\[
  U\ket{\psi}
  =e^{i\theta}(u_1\otimes u_2)\ket{B},
\]
which is also maximally entangled.  Thus the output ray belongs both to
$\M_d$ and to $U\M_d$.
\end{proof}

Two bipartite gates $U$ and $A$ are called \emph{locally equivalent}
when
\[
  U=L_{\mathrm{out}}A L_{\mathrm{in}},
\]
where $L_{\mathrm{in}}$ and $L_{\mathrm{out}}$ are local product
unitaries.  In this situation we also call $U$ a \emph{locally
dressed} version of $A$.  The lemma gives a sufficient, constructive
criterion for any such factorization.

Equivalently, the proof follows the state through the three factors:
\[
  \ket\psi
  \xmapsto{v_1\otimes v_2}\ket B
  \xmapsto{A}e^{i\theta}\ket B
  \xmapsto{u_1\otimes u_2}
  e^{i\theta}(u_1\otimes u_2)\ket B.
\]
It is not claimed to characterize every gate having the UBB property.

\subsection{A Bell-diagonal family in arbitrary dimension}

Let $\mathbb Z/d\mathbb Z$ denote the cyclic group of residue classes;
we represent its elements by $0,1,\ldots,d-1$, and all index arithmetic
below is modulo $d$.  Set $\zeta_d=e^{2\pi i/d}$.  Define the shift and
clock, or Weyl, operators
on the computational basis of $\C^d$ by
\[
  X_d\ket j=\ket{j+1\!\!\!\pmod d},
  \qquad
  Z_d\ket j=\zeta_d^j\ket j.
\]
Both operators are unitary.  They obey
$Z_dX_d=\zeta_dX_dZ_d$ and generate the finite-dimensional analogue of
phase-space translations.
Recall the reference maximally entangled state $\ket{\Phi_d}$ from
Subsection~2.2.  The generalized Bell states
\begin{equation}
  \ket{B_{ab}}
  :=(I_d\otimes X_d^aZ_d^b)\ket{\Phi_d}
  =\frac1{\sqrt d}\sum_{j=0}^{d-1}
    \zeta_d^{bj}\ket{j}\otimes\ket{j+a},
  \qquad a,b\in\mathbb Z/d\mathbb Z,
  \label{eq:generalized-Bell}
\end{equation}
form an orthonormal basis.  Indeed,
\begin{align}
  \braket{B_{ab}}{B_{a'b'}}
  &=\delta_{a,a'}\frac1d
    \sum_{j=0}^{d-1}\zeta_d^{(b'-b)j}
   =\delta_{a,a'}\delta_{b,b'}.
  \label{eq:generalized-Bell-orthonormality}
\end{align}
The last step is the finite geometric-series identity: the sum of all
powers of a nontrivial $d$th root of unity is zero.  There are $d^2$
such orthonormal states in the $d^2$-dimensional bipartite Hilbert
space, so they form a basis.

Each state is maximally entangled.  This follows immediately from
\eqref{eq:generalized-Bell}, because it is obtained from $\ket{\Phi_d}$
by a unitary on the second subsystem.  Directly,
\begin{align}
  \rho_A(B_{ab})
  &=\Tr_B\proj{B_{ab}}
    \nonumber\\
  &=\frac1d\sum_{j,k=0}^{d-1}
    \zeta_d^{b(j-k)}\ket j\!\bra k
    \braket{k+a}{j+a}
   =\frac{I_d}{d}.
  \label{eq:generalized-Bell-reduced-state}
\end{align}

Let
$\boldsymbol\theta=(\theta_{ab})_{a,b\in\mathbb Z/d\mathbb Z}$ with each
$\theta_{ab}\in\mathbb R$ understood modulo $2\pi$.  Consider an
operator diagonal in the generalized Bell basis,
\begin{equation}
  A_{\boldsymbol\theta}
  =\sum_{a,b\in\mathbb Z/d\mathbb Z}
    e^{i\theta_{ab}}\proj{B_{ab}}.
  \label{eq:Bell-diagonal}
\end{equation}
Because the projectors are mutually orthogonal and sum to the identity,
\begin{equation}
  A_{\boldsymbol\theta}^\dagger A_{\boldsymbol\theta}=I_{d^2},
  \qquad
  A_{\boldsymbol\theta}\ket{B_{ab}}
  =e^{i\theta_{ab}}\ket{B_{ab}}.
  \label{eq:Bell-diagonal-action}
\end{equation}
Thus $A_{\boldsymbol\theta}\in U(d^2)$ for arbitrary phases.  Moreover,
\[
  \det A_{\boldsymbol\theta}
  =\prod_{a,b}e^{i\theta_{ab}}
  =e^{i\sum_{a,b}\theta_{ab}}.
\]
The additional condition
$\sum_{a,b}\theta_{ab}=0$ modulo $2\pi$ places the operator in
$\SU(d^2)$.  This determinant-one normalization loses no projective
information because a global phase does not affect entanglement.

Lemma~\ref{lem:eigenvector} now proves the UBB property for every
locally dressed gate
\[
  U=(u_1\otimes u_2)A_{\boldsymbol\theta}(v_1\otimes v_2).
\]
More precisely, it returns the entire orthonormal maximally entangled
input basis
\begin{equation}
  \ket{\psi_{ab}}
  =(v_1\otimes v_2)^\dagger\ket{B_{ab}},
  \qquad
  U\ket{\psi_{ab}}
  =e^{i\theta_{ab}}(u_1\otimes u_2)\ket{B_{ab}}.
  \label{eq:Bell-diagonal-solutions}
\end{equation}
This construction works for every $d$; no prime-power hypothesis is
used.  The prime-power condition is needed only for the theorem about
arbitrary global unitaries.

\subsection{A qutrit example}

For $d=3$, write $\zeta_3=e^{2\pi i/3}$.  The notation
$\ket{j,j+a}$ below means
$\ket j\otimes\ket{j+a\pmod3}$.  The nine states
\[
  \ket{B_{ab}}
  =\frac1{\sqrt3}\sum_{j=0}^{2}
  \zeta_3^{bj}\ket{j,j+a},
  \qquad a,b\in\{0,1,2\},
\]
are the standard qutrit Bell basis.  For real parameters
$\alpha,\beta$, consider the two-parameter Bell-diagonal family
\begin{align}
  A_{\alpha,\beta}
  ={}&
  e^{i\alpha}\proj{B_{00}}
  +e^{i\beta}\proj{B_{01}}
  +e^{-i(\alpha+\beta)}\proj{B_{02}}
  \nonumber\\
  &+\sum_{(a,b)\notin\{(0,0),(0,1),(0,2)\}}
    \proj{B_{ab}} .
  \label{eq:qutrit-example}
\end{align}
Its nine eigenvalues are
$e^{i\alpha}$, $e^{i\beta}$, $e^{-i(\alpha+\beta)}$, and six copies of
$1$.  Their product is one, so
$A_{\alpha,\beta}\in\SU(9)$.  To see why this is generically a
nonlocal gate, apply it to the product vector $\ket{00}$:
\[
  A_{\alpha,\beta}\ket{00}
  =\frac13\sum_{j=0}^{2}c_j\ket{jj},
  \qquad
  c_j=e^{i\alpha}+e^{i\beta}\zeta_3^j
      +e^{-i(\alpha+\beta)}\zeta_3^{2j}.
\]
For generic $(\alpha,\beta)$, at least two coefficients $c_j$ are
nonzero.  The displayed sum is already Schmidt-diagonal, so two nonzero
terms make the output non-product and therefore entangled.
A local product gate would send every product vector to another product
vector; hence these generic members cannot be local.  Special values
do include local gates: for example, $A_{0,0}=I_9$.

For arbitrary one-qutrit unitaries
$u_1,u_2,v_1,v_2\in U(3)$, define
\[
  U=(u_1\otimes u_2)A_{\alpha,\beta}(v_1\otimes v_2),
\]
and set
\[
  \ket{\psi_{ab}}
  =(v_1\otimes v_2)^\dagger\ket{B_{ab}}
\]
for $a,b\in\{0,1,2\}$.  Each input is maximally entangled and has the
maximally entangled output
\begin{equation}
  U\ket{\psi_{ab}}
  =e^{i\theta_{ab}}(u_1\otimes u_2)\ket{B_{ab}},
  \qquad
  (\theta_{ab})=
  \begin{pmatrix}
    \alpha&\beta&-\alpha-\beta\\
    0&0&0\\
    0&0&0
  \end{pmatrix}.
  \label{eq:qutrit-output-phases}
\end{equation}
Here rows are indexed by $a=0,1,2$ and columns by $b=0,1,2$.
For instance,
\begin{align*}
  \ket{\psi_{00}}
  &=(v_1\otimes v_2)^\dagger
    \frac{\ket{00}+\ket{11}+\ket{22}}{\sqrt3},\\
  U\ket{\psi_{00}}
  &=e^{i\alpha}(u_1\otimes u_2)
    \frac{\ket{00}+\ket{11}+\ket{22}}{\sqrt3}.
\end{align*}
The example therefore supplies nine explicit maximally entangled
input-output pairs.

\subsection{Why Bell diagonalization is not universal beyond two qubits}

For two qubits, the KAK theorem says that every global unitary is
locally equivalent to a Bell-diagonal one.  This exceptional statement
does not extend verbatim to $d>2$.  Scalar phases of the four one-body
local factors may be absorbed into the overall phase, so for a
determinant-one parameter count they may be taken in $\SU(d)$.  The
four local factors contribute at most $4(d^2-1)$ real parameters.  A
Bell-diagonal core in $\SU(d^2)$ contributes at most another $d^2-1$
independent eigenphases.  Thus the locally dressed family has at most
\begin{equation}
  4(d^2-1)+(d^2-1)=5(d^2-1)
  \label{eq:Bell-diagonal-parameter-count}
\end{equation}
parameters, whereas
$\dim_{\mathbb R}\SU(d^2)=d^4-1$.  The deficit is
\[
  (d^4-1)-5(d^2-1)
  =(d^2-1)(d^2-4)>0
  \qquad(d\geq3).
\]
For $d=2$, both parameter counts equal $15$, which is consistent with
the KAK theorem, although equality of counts alone would not prove a
decomposition.  For $d\geq3$, parameter redundancies can only lower
the dimension.  By Sard's theorem
\cite[Theorem~6.10 and Corollary~6.12]{LeeSmoothManifolds}
\hypersetup{citecolor=blue!55!black}, the image of a smooth
parameterization from this lower-dimensional parameter space has
measure zero, hence empty interior, in $\SU(d^2)$; in particular it
cannot cover the group.  Therefore locally dressed generalized
Bell-diagonal gates cannot exhaust $\SU(d^2)$ once $d\geq3$.
This does not contradict Theorem~\ref{thm:main}: the eigenvector
criterion describes a constructive sufficient family, whereas the
Floer argument proves that an appropriate maximally entangled input
exists for every gate in prime-power local dimension, even when no
Bell-diagonalization is available.

\section{Scope and limitations}
\label{sec:discussion}

\subsection{Two tensor-product structures}

A global unitary may be viewed either as a gate acting on states or as a
change of tensor-product structure.  In the active gate picture,
Theorem~\ref{thm:main} provides an input ray $[\psi]\in\M_d$ such that,
with $[\chi]=[U\psi]$, the output ray also satisfies $[\chi]\in\M_d$.
Because $[\psi]\in\M_d$, one also has $[\chi]\in U\M_d$.  Thus it is
the output ray $[\chi]\in\M_d\cap U\M_d$ that has the two descriptions.
In the passive language, the same ray is maximally entangled for both
the standard splitting \eqref{eq:standard-tps} and the $U$-rotated
splitting \eqref{eq:rotated-tps}.  This is the
sense in which the state is ``mutually maximally entangled.''  The phrase
should not be confused with \emph{mutually unbiased} states or bases,
which impose an overlap condition rather than simultaneous maximal
entanglement.  Explicitly, two orthonormal bases
$\{\ket{e_j}\}$ and $\{\ket{f_k}\}$ of a $D$-dimensional space are
mutually unbiased when
$|\braket{e_j}{f_k}|^2=1/D$ for every $j,k$
\cite{PuchalaEtAl,ZyczkowskiEuler}.

The intersection formulation applies symplectic topology to arbitrary
global gates because the admissible set is the full manifold $\M_d$,
rather than a fixed finite Bell basis.  A unitary induces a Hamiltonian
diffeomorphism of projective state space, and its endpoint maps
$\M_d$ to $U\M_d$.  Non-displaceability then implies that this image
intersects the initial Lagrangian manifold.

\subsection{Non-prime-power dimensions}

The prime-power restriction enters through the self-Floer calculation
in Theorem~\ref{thm:wide-narrow}; it is not produced by an explicit
construction using a finite field, meaning a finite algebraic system
with addition, multiplication, and division by nonzero elements.  If
$d=p^r$, characteristic $p$
makes the self-Floer cohomology of $\M_d$ nonzero, which detects
non-displaceability.  If $d$ is not a prime power, the same theorem says
that this self-Floer cohomology vanishes over every coefficient field
\cite{SmithCasebook}.

This restriction pertains to the method rather than to the UBB
property itself.  Vanishing self-Floer cohomology does not imply
Hamiltonian displaceability.  The non-prime-power case is therefore not
decided by the invariant used here.

This leaves two natural conjectures.  The first is the original
quantum-information statement, now reduced to local dimensions that are
not prime powers.

\begin{conjecture}[UBB in every local dimension]\label{conj:ubb-all-d}
For every integer $d\geq2$ and every $U\in U(d^2)$,
\[
  \M_d\cap U\M_d\ne\varnothing.
\]
Equivalently, every bipartite unitary maps at least one maximally
entangled input state to a maximally entangled output state.
\end{conjecture}


The symplectic argument suggests a genuinely stronger extension.

\begin{conjecture}[Symplectic strengthening]\label{conj:symplectic-all-d}
For every integer $d\geq2$, the Lagrangian manifold
$\M_d\subset\CP^{d^2-1}$ is Hamiltonian non-displaceable.  Equivalently,
\[
  \M_d\cap\phi(\M_d)\ne\varnothing
\]
for every Hamiltonian diffeomorphism $\phi$ of
$(\CP^{d^2-1},\omega_{\mathrm{FS}})$, and hence for every
symplectomorphism in the identity component.
\end{conjecture}

Conjecture~\ref{conj:symplectic-all-d} implies
Conjecture~\ref{conj:ubb-all-d}, but the converse need not hold: the
unitary group probes only a small finite-dimensional family of
Hamiltonian motions.  Theorem~\ref{thm:main} proves both conjectures in
prime-power dimensions.  For other dimensions the vanishing result in
Theorem~\ref{thm:wide-narrow} shows only that the particular self-Floer
class used here cannot establish them; it is not evidence for a
counterexample.

\subsection{Constructive aspects}

The proof is non-constructive: for a general prime-power $d$ and a
given matrix $U$, it does not determine an intersection point.
The explicit eigenvector method of Section~\ref{sec:eigenvector} and
the numerical methods studied in \cite{BrahmachariEtAl} address the
constructive side for particular gates and finite dimensions.

The UBB property also occurs in the study of bipartite gate geometry
and \emph{dual-unitary} operators.  To define the latter, write
$U_{kl,ij}=\langle k,l|U|i,j\rangle$ and form the reshuffled matrix
$R(U)$ by
\[
  R(U)_{ki,lj}:=U_{kl,ij}.
\]
A bipartite gate is dual-unitary when both $U$ and $R(U)$ are unitary
\cite{BrahmachariEtAl}.
Related structures that preserve maximal entanglement occur in
generalized transposition maps, quantum operations studied as extensions
of ordinary matrix transposition \cite{LieKim}.  These are literature pointers, not
additional ingredients in the proof; they motivate related intersection
questions, but no equivalence with the argument above is asserted here.

\section{Concluding remarks}

The maximally entangled locus satisfies
\[
  \M_d
  \cong\SU(d)/Z(\SU(d))
  =\PSU(d)
  \subset\CP^{d^2-1}.
\]
It is a Lagrangian manifold because it has half the ambient real dimension and the
Fubini--Study form vanishes on its tangent spaces.  These facts supply
the boundary geometry needed for Lagrangian Floer theory.  Monotonicity
and the minimal Maslov number $N_{\M_d}=2d\geq4$ place it in the
$N_L\geq3$ compactness regime used in the monotone Floer construction.
When $d=p^r$, the calculation in characteristic $p$ makes
self-Floer cohomology nonzero, so Hamiltonian invariance prevents
displacement under every Hamiltonian diffeomorphism.  Since
$H^1(\CP^{d^2-1};\mathbb R)=0$, this is equivalently non-displaceability
under every symplectomorphism in the identity component.  Projective
unitary transformations form a special subfamily, giving
$\M_d\cap U\M_d\ne\varnothing$ for every $U\in U(d^2)$ and hence the
UBB property in prime-power dimensions.

For $d=2$, the KAK decomposition is stronger in a constructive sense:
the Bell eigenbasis of the Cartan core yields four explicit orthonormal
maximally entangled inputs.  In arbitrary $d$, every locally dressed
generalized Bell-diagonal gate likewise has $d^2$ explicit solutions,
but these gates do not exhaust all higher-dimensional unitaries.  The
Floer proof covers arbitrary gates in prime-power local dimension while
remaining non-constructive.  The present invariant does not decide the
non-prime-power case, where both the UBB conjecture and its stronger
symplectic form remain open. Our numerical simulations for $d\leq 100$ indicate, however, that $\M_d\cap U\M_d\ne\varnothing$ for every $U\in U(d^2)$ also for non-prime-power dimension $d$.

\section*{Acknowledgements}

It is a pleasure to thank Pawe{\l} 
Nurowski for fruitful discussions.
We are grateful to 
Jaros{\l}aw Buczy{\'n}ski 
and Wojciech Bruzda, organisers of the
research program
{\sl Algebraic Geometry with Applications to Tensors and Secants}
held in Warsaw in October 2022, during which this project was initiated.
Illustrative examples presented in Section 4 
were constructed with some aid of Chat GPT Pro Sol 5.6.
K{\.Z} acknowledges financial support from the European Union through ERC Advanced Grant TAtypic, Project No. 101142236.
\section*{Data Availability Statement}
The authors declare that the manuscript has no associated data.
\section*{Competing Interests}
The authors have no relevant financial or non-financial interests to disclose.

\end{document}